# VesiBlot: Label-free proteoform profiling of individual extracellular vesicles

Yanjun Yang[a #], Luyao Zhao[b #], Yingchuan Zhang[c], Yaochao Zheng[d], Pouria Fattahi[a], Yao Yao[d], Wenxuan Zhong[c], Ping Ma[c], Leidong Mao[e], Kenan Song[f], Yong Teng[g], Yiping Zhao*[h], Yang Liu*[a, i]

[a]School of Chemical, Materials and Biomedical Engineering, College of Engineering, The University of Georgia, Athens, Georgia 30602, USA

[b]Department of Chemistry, The University of Georgia, Athens, Georgia 30602, USA

[c]Department of Statistics, Franklin College of Arts and Sciences, The University of Georgia, Athens, Georgia 30602, USA

[d]Department of Animal & Dairy Science, College of Agricultural & Environmental Sciences, The University of Georgia, Athens, Georgia 30602, USA

[e]School of Electrical and Computer Engineering, College of Engineering, The University of Georgia, Athens, Georgia 30602, USA

[f]School of Environmental, Civil, Agricultural & Mechanical Engineering, College of Engineering, University of Georgia, Athens, Georgia 30602, USA

[g]Department of Hematology and Medical Oncology, Winship Cancer Institute, Emory University, Atlanta, Georgia 30322, USA

[h]Department of Physics and Astronomy, The University of Georgia, Athens, Georgia 30602, USA

[i]Institute of Bioinformatics, The University of Georgia, Athens, Georgia 30602, USA

[#] These authors contributed equally to this work.

*Email: Yiping Zhao (zhaoy@uga.edu); Yang Liu (liuy@uga.edu)

# ABSTRACT

Extracellular vesicles (EVs) mediate intercellular communication through their molecular cargo, yet how different molecular forms of a protein are distributed among individual vesicles is poorly understood. Here we introduce VesiBlot, a label-free platform that combines microscale electrophoresis with surface-enhanced Raman spectroscopy to profile proteins and distinguish their molecular forms within individual EVs. Vertical electrotransfer preserves electrophoretic separation, linking protein-specific vibrational fingerprints to apparent molecular mass. We profile six proteins in small EVs and five in large oncosomes derived from four head and neck cancer cell lines. The distributions of vimentin and programmed death-ligand 1 (PD-L1) in small EV populations agree closely with nanoflow cytometry measurements. Despite comparable overall vimentin positivity (38.2% and 42.2%), two small EV populations differ substantially in the prevalence of the vimentin species with higher apparent molecular mass (35.8% and 13.0%). The co-occurrence of electrophoretically distinct PD-L1 species also differs between small EVs and large oncosomes. These findings show that measurements of total protein alone can conceal substantial differences in the molecular composition of individual vesicles.

# INTRODUCTION

Extracellular vesicles (EVs) are membrane-enclosed particles released by cells that mediate intercellular communication through the transport of proteins, lipids, nucleic acids, and other molecular cargo.[1,2] EV-associated proteins participate in diverse biological processes, including immune regulation, cellular signaling, tumor progression, and metastasis, and represent a valuable source of biomarkers for disease diagnosis and therapeutic monitoring. EVs exhibit considerable heterogeneity in size, biogenesis, molecular composition, and biological function. For example, small extracellular vesicles (sEVs), typically less than 200 nm in diameter, and large oncosomes (LOs), unusually large tumor-derived EVs ranging from 1 to 10 μm, exhibit distinct protein compositions and biological properties.[2,3] Moreover, EVs released from the same cellular population can differ substantially in their protein abundance and composition. Conventional population-level measurements average these molecular differences across large numbers of vesicles, obscuring biologically relevant subpopulations and protein co-occurrence patterns.[4-6] EV protein heterogeneity extends beyond differences in protein abundance, as alternative splicing, proteolytic processing, and post-translational modifications can generate distinct molecular forms of the same protein, collectively referred to as proteoforms.[7,8] Characterizing protein abundance, composition, and molecular forms at the individual-vesicle level is therefore important for understanding EV heterogeneity and its relationship to cellular origin and biological function.

Conventional EV protein analysis primarily relies on western blotting, enzyme-linked immunosorbent assays (ELISA), and mass spectrometry (MS). Western blotting provides information on protein identity and apparent molecular mass, ELISA enables sensitive quantification of selected proteins, and MS-based proteomics offers broad molecular coverage and identification of protein modifications.[2,9] However, these methods are generally implemented using pooled EV preparations and consequently cannot determine how individual proteins are distributed or co-occur within individual vesicles. To address this limitation, considerable efforts have been directed toward developing single-EV protein analysis technologies. High-sensitivity flow cytometry enables rapid multiparametric characterization of individual EVs, with particle detection down to approximately 40 nm and analysis rates of up to 10,000 particles per minute.[10] More recently, DNA-assisted immunoassays, including proximity barcoding assays, immuno-droplet digital polymerase chain reaction, and sequencing-based protein analysis, have substantially expanded the sensitivity and multiplexing capabilities of single-EV measurements.[11-13] Advances in rolling-circle amplification (RCA),[14] hydrogel-based confinement,[15] and expansion microscopy[16] have further enabled highly sensitive, and in some cases single-molecule-level, detection of EV-associated proteins. Despite these advances, most existing single-EV protein assays rely on predefined affinity probes, predominantly targeting accessible surface epitopes. Their analytical performance therefore depends on probe availability, specificity, and epitope accessibility. Moreover, these approaches generally lack an independent molecular separation dimension and cannot readily distinguish different molecular-mass species recognized by the same affinity probe. Developing an analytical platform that combines high sensitivity, molecular separation, and label-free protein detection would therefore provide complementary information beyond conventional single-EV protein measurements.

Single-cell western blotting (scWB) provides an attractive framework for addressing these limitations by integrating microscale protein electrophoresis with spatially resolved protein detection. Originally developed by Hughes and colleagues, scWB combines microwell-based single-cell isolation, in situ lysis, polyacrylamide (PA) gel electrophoresis, protein immobilization, and subsequent immunoprobing within a miniaturized platform.[17] Compared with affinity-based protein assays without prior molecular separation, scWB introduces electrophoretic mobility as an independent analytical dimension, enabling discrimination of proteins with different apparent molecular masses and resolution of certain protein isoforms and proteoforms.[18-21] Subsequent developments in hydrogel engineering, sample confinement, and post-separation signal amplification have improved its separation performance and analytical sensitivity.[19,22,23] Nevertheless, extending conventional scWB from individual cells to individual EVs remains challenging because of the substantially smaller quantities of protein available in EVs, particularly sEVs. Protein loss during sample preparation, restricted antibody transport within the PA-gel matrix, and limited fluorescence detection sensitivity further constrain the detection of low-abundance proteins. [8,17,22,23] In addition, conventional scWB remains dependent on protein-specific antibodies and identifies electrophoretically separated proteins through epitope recognition rather than their intrinsic molecular characteristics. A detection strategy that retains the electrophoretic information generated by scWB while providing highly sensitive and label-free molecular identification could therefore extend its capabilities for single-EV protein analysis.

Surface-enhanced Raman spectroscopy (SERS) offers a promising approach for achieving label-free protein detection. By amplifying Raman scattering through localized electromagnetic fields generated by plasmonic nanostructures, SERS enables highly sensitive detection of intrinsic molecular vibrational fingerprints without requiring fluorescent labels or protein-specific antibodies.[24-27] Protein SERS spectra contain vibrational information associated with amino acid residues, peptide backbones, and molecular conformations, providing a basis for protein discrimination and potentially probing differences in protein molecular states.[24,28,29] SERS has also been increasingly applied to EV characterization, demonstrating its potential for label-free molecular profiling and disease-associated EV discrimination.[30] However, direct SERS analysis of intact EVs or EV lysates generally produces composite spectra originating from multiple molecular constituents, including proteins, lipids, and nucleic acids. The extensive overlap of vibrational bands among proteins, together with variations in molecular adsorption, orientation, and local electromagnetic enhancement, complicates the identification and quantitative analysis of individual proteins in complex biological mixtures.[31,32] Integrating electrophoretic separation with SERS offers a route to address these challenges by spatially separating protein components before spectroscopic detection, thereby reducing spectral complexity and providing electrophoretic mobility as complementary information for protein identification. A critical challenge in realizing this integration is the efficient transfer of electrophoretically separated proteins from the PA-gel matrix to the SERS substrate surface while minimizing analyte loss and lateral band broadening. Addressing this transfer challenge is particularly important for EV analysis, where both the limited protein abundance and preservation of electrophoretic resolution determine the sensitivity and molecular discrimination capability of the integrated platform.

Here, we develop VesiBlot, a platform that integrates microscale electrophoretic separation adapted from scWB with SERS for sensitive, label-free protein and proteoform profiling of sEVs and LOs. The platform combines microwell-based sample isolation, microscale electrophoretic separation, electrically driven protein transfer onto silica-coated silver nanorod ($AgNR@SiO_2$) arrays, spatially resolved SERS detection, and deep learning-based spectral extraction. We systematically investigate the transport mechanisms governing protein transfer from the PA gel to the SERS substrate and establish an electrically driven transfer strategy that achieves an estimated protein recovery of approximately 95% within 20 s while retaining spatially resolved protein distributions. By combining electrophoretic separation with digital SERS detection and computational spectral extraction, the platform enables protein detection at nominal loading levels as low as 10 copies per microwell and resolves individual protein contributions from complex mixtures and EV lysates. We subsequently apply VesiBlot to characterize EV-associated proteins in sEVs and LOs derived from four head and neck cancer cell lines, with complementary flow cytometry measurements providing independent characterization. Furthermore, comparison of individual sEVs, LOs, and their parental cells reveals distinct patterns of protein abundance, co-occurrence, and electrophoretically resolved vimentin and Programmed death-ligand 1 (PD-L1) proteoforms. By integrating electrophoretic molecular separation with intrinsic vibrational fingerprinting, VesiBlot provides a label-free analytical framework for investigating protein composition and molecular heterogeneity across distinct EV populations.

# RESULTS & DISCUSSION

## Design and working principle of VesiBlot for label-free protein profiling of extracellular vesicles

To enable sensitive, label-free protein profiling of individual EVs, we developed VesiBlot, a microscale Raman spectroscopic protein blotting platform that integrates microwell-based sample isolation, electrophoretic protein separation, electrically driven protein transfer, spatially resolved SERS mapping, and deep learning-based spectral extraction (**Figure 1a**). Unlike conventional scWB, which relies on antibody-based recognition of electrophoretically separated proteins, VesiBlot identifies protein components through their intrinsic vibrational fingerprints. The integration of electrophoretic separation with SERS detection provides two complementary dimensions of molecular information: electrophoretic mobility associated with apparent molecular mass and vibrational fingerprints associated with molecular composition. This combination reduces the complexity of direct SERS measurements of biological mixtures and provides a basis for component-resolved protein identification and quantification.

The analytical workflow begins with loading individual EVs into microwells patterned within a PA gel (**Figure 1a**). Following in situ lysis, the released proteins are electrophoretically separated within the surrounding PA-gel matrix under an electric field applied parallel to the gel surface. A second electric field is subsequently applied perpendicular to the gel surface to drive the separated proteins vertically onto the underlying SERS substrate. This orthogonal electrotransfer configuration is designed to minimize analyte loss and lateral redistribution during protein transfer, thereby retaining the spatial information established during electrophoresis. Spatially resolved SERS spectra are subsequently collected along the electrophoretic separation direction. A deep learning-based spectral extraction model is employed to recover individual protein contributions from the measured spectra and reconstruct their spatial intensity distributions. The resulting protein profiles provide information on protein identity, relative abundance, and electrophoretic migration position without requiring protein-specific labeling.

For sensitive detection of the vertically transferred proteins, we applied AgNR@$SiO_2$ arrays as the SERS substrate. The underlying AgNR arrays have demonstrated high SERS enhancement factors (up to $10^9$), good signal reproducibility (~10% relative variation), and spatial uniformity.[32-36] A conformal $SiO_2$ coating, formed through the hydrolysis of tetraethyl orthosilicate, was introduced to reduce surface contamination and improve substrate stability and biocompatibility. Representative scanning electron microscopy (SEM) images reveal densely packed, tilted nanorods with an average diameter of ~100 nm, length of ~1 μm, inclination angle of $77 \pm 1°$, and density of $12 \pm 1$ rods/$\mu m^2$ **(Figure 1b)**. The resulting AgNR@$SiO_2$ substrate provides a stable and sensitive interface for spatially resolved detection of electrophoretically separated proteins. The transferred proteins were analyzed using a Raman microscope equipped with a motorized sample stage, enabling spatially resolved spectral acquisition across the electrophoretic separation regions (**Figure 1c**).

The microwell-patterned PA gel provides spatially defined sample compartments for parallel EV processing (**Figure 1d**). Fluorescence microscopy of labeled EVs was used to visualize their localization within individual microwells (**Figure 1e**). Although fluorescence labeling was employed to examine EV loading, the subsequent protein detection workflow relies on intrinsic SERS signals and does not require fluorescent labels or protein-specific antibodies. Representative reconstructed protein maps demonstrate the detection and spatial localization of six EV-associated proteins, including Epithelial cell adhesion molecule (EpCAM), Vimentin, PD-L1, Heat shock protein 70 (Hsp70), Cluster of differentiation 63 (CD63), and ALG-2-interacting protein X (ALIX) (**Figure 1f**). The distinct spatial distributions of these proteins illustrate the complementary roles of electrophoretic separation and computational spectral extraction in resolving individual protein components.

A central challenge in VesiBlot is achieving efficient protein transfer from the three-dimensional PA-gel matrix to the SERS-active surface without compromising the electrophoretic resolution. Insufficient transfer reduces detection sensitivity, particularly for low-abundance proteins in individual EVs, whereas excessive lateral diffusion can cause adjacent protein bands to overlap and diminish molecular discrimination. We therefore first systematically investigated passive diffusion and electrically driven protein transfer to establish the operating conditions for sensitive SERS detection while retaining electrophoretically encoded spatial information.

## Characterization of passive protein transfer from the PA gel to the SERS substrate

Integration of microscale electrophoretic separation with SERS detection requires efficient transfer of proteins from the PA gel to the SERS substrate while preserving their spatial distributions. We first investigated passive diffusion using fluorescently labeled ovalbumin (OVA-555) as a model protein. OVA-555 Proteins (2 mg/mL) loaded into the PA gel microwells were allowed to diffuse toward the underlying SERS substrate, and the spatial distribution of transferred proteins was characterized by SERS mapping (**Figure 2a**). COMSOL simulations show that proteins diffuse in both the vertical and lateral directions, resulting in progressive spreading and decreasing local protein concentration within the gel (**Figure 2b**). Experimentally, the characteristic SERS signals of OVA-555 were strongest near the center of the transferred protein area and substantially weaker at distances beyond 300 μm (**Figure 2c**). SERS intensity maps acquired at different diffusion times show progressive protein accumulation on the SERS substrate accompanied by substantial lateral spreading (**Figure 2d**).

The simulated and experimentally measured spatial intensity profiles at diffusion times ranging from 10 to 120 min are compared in **Figures 2e** and **2f**. Both exhibit approximately Gaussian distributions, with increasing central intensities and progressive broadening over time. The experimentally measured SERS intensity at the center of the transferred protein area increased with diffusion time and approached a plateau after 90 min (**Figure 2g**). And the width of the transferred protein area continued to increase from approximately 180 μm at 10 min to 520 μm at 120 min (**Figure 2h**). The spatial intensity profiles were fitted using Gaussian functions, and the resulting spatial variance ($\sigma^2$) was analyzed using the one-dimensional diffusion equation: $\sigma^2(t) = \sigma_0^2 + 2Dt$, where $\sigma_0^2$ is the initial spatial variance, $t$ is the diffusion time, and $D$ is the effective diffusion coefficient. The spatial variance increased approximately linearly with diffusion time (**Figure 2i**), consistent with Fickian diffusion. From the slope of the linear fit, the effective diffusion coefficient was estimated to be approximately $2.6 \times 10^{-12}$ $m^2/s$. The SERS intensity profiles were converted into estimated protein surface density profiles using the calibration curve obtained for OVA-555 (**Figure 2j**). After 120 min of diffusion, the protein surface density at the center of the transferred area reached approximately 230 molecules/$\mu m^2$. Integration of the protein surface density over the transferred area yielded the total number of protein molecules on the SERS substrate (**Figure 2k**), which increased to approximately $4.8 \times 10^7$ molecules at 120 min. However, this quantity accounted for less than 10% of the protein molecules initially loaded into the microwell of the gel (**Figure 2l**). Although extending the diffusion time increased the total number of transferred molecules, the SERS intensity at the center of the transferred protein area approached a plateau after 90 min because additional protein accumulation was accompanied by lateral spreading.

Passive diffusion is therefore limited by both inefficient protein recovery and spatial dilution of transferred proteins. The former reduces the total number of protein molecules available for SERS detection, whereas the latter reduces the number of molecules within the laser detection area and compromises electrophoretic separation resolution. Both effects are particularly detrimental to individual-EV protein analysis because of the limited number of protein molecules available in each vesicle. An alternative transfer strategy is thus required to improve protein recovery while preserving the spatial distributions established during electrophoresis.

## Electrically driven protein transfer with high recovery and preserved spatial resolution

An effective protein transfer process should recover nearly all proteins from the PA gel without disturbing the spatial distribution established during electrophoresis. To achieve this, we applied an electric field perpendicular to the gel surface to drive proteins vertically toward the underlying

$AgNR@SiO_2$ substrate (**Figure 3a**). Unlike passive diffusion, electrically driven transfer accelerates vertical protein transport and increases the amount of proteins transferred to the SERS substrate while minimizing lateral diffusion.[37]

To characterize electrically driven protein transfer, OVA-555 at an initial concentration of 5 µg/mL was loaded into the PA gel microwells. Cross-sectional confocal fluorescence images of the PA gel show the progressive downward migration of OVA-555 under the applied electric field (**Figure 3b**). As the transfer time increased, the fluorescence intensity within the gel gradually decreased, with little residual fluorescence observed after 30 s, indicating efficient protein removal from the PA gel. SERS spectra acquired at different lateral positions exhibited characteristic signals of OVA-555 primarily within ±16 μm of the center of the transferred protein area, with substantially weaker signals beyond ±25 μm (**Figure 3c**). The corresponding SERS intensity maps show increasing protein-associated signals on the substrate with minimal lateral spreading of the transferred proteins (**Figure 3d**). These observations indicate that proteins can be transferred from the gel to the SERS substrate while maintaining their spatial confinement.

The SERS intensity profiles acquired at different transfer times show a rapid increase in signal intensity within 15-20 s, while the spatial width remained nearly unchanged (**Figure 3e**). Despite a 400-fold lower initial protein concentration (5 µg/mL versus 2 mg/mL), active transfer for 120 s yielded a maximum protein surface density of approximately 1,250 molecules/$\mu m^2$, 5.4 times that obtained after 120 min of passive diffusion (~230 molecules/$\mu m^2$) (**Figure 3f**). This increase in local protein density is beneficial for SERS detection, as a larger number of protein molecules are available within the laser detection area. The spatial width and transfer efficiency obtained using passive diffusion and active transfer are directly compared in **Figures 3g** and **3h**. While the width of the protein distribution increased to approximately 520 μm after 120 min of passive diffusion, it remained approximately 40-45 μm during active transfer, even when the transfer time was extended to 120 s. More importantly, the estimated protein transfer efficiency reached approximately 95% within 20 s, compared with less than 10% after 120 min of passive diffusion. Thus, nearly all the initially loaded proteins were recovered on the SERS substrate with minimal lateral spreading. For electrophoretically separated protein mixtures, maintaining such spatial confinement is essential to minimize additional overlap between adjacent protein bands during transfer. The combination of high protein recovery and limited lateral spreading also increases the local protein density, which is important for detecting low-abundance proteins in individual EVs.

We further examined the effects of applied voltage and protein molecular weight on transfer kinetics using three fluorescently labeled model proteins: ovalbumin (OVA-555, 45 kDa), bovine serum albumin (BSA-488, 66.5 kDa), and immunoglobulin G (IgG-647, 150 kDa). For all three proteins, increasing the applied voltage from 1 to 3 V accelerated protein transfer, while the final SERS intensities remained relatively comparable for each protein (**Figures 3i–k**). At 1 V, the characteristic transfer times were approximately 18, 35, and 100 s for OVA, BSA, and IgG, respectively. Increasing the voltage to 3 V reduced these times to approximately 5, 10, and 30 s (**Figure 3l**). The longer transfer times observed for proteins with higher molecular weights are consistent with their lower electrophoretic mobilities within the PA gel. These results also suggest that the applied voltage and transfer duration should be selected according to the molecular weight range of the target proteins to minimize differential protein recovery. Electrically driven vertical transfer therefore allows the molecular abundance and spatial information obtained through microscale electrophoresis to be largely retained on the SERS substrate. This is particularly important for single-EV protein profiling, where protein loss directly limits detection sensitivity and additional band broadening compromises the discrimination of individual proteins and their proteoforms.

## Spatially resolved protein separation and low-copy-number detection

Having established efficient protein transfer from the PA gel to the SERS substrate with minimal lateral spreading, we next examined the separation of individual proteins in mixtures and the detection of proteins at low copy numbers. Following electrophoretic separation and vertical protein transfer, spatially resolved SERS mapping was performed on the AgNR@$SiO_2$ substrate to obtain both the spectral signatures and spatial distributions of the separated proteins (**Figure 4a**). We first examined the electrophoretic separation and SERS detection of BSA-488. Representative SERS spectra acquired at different migration distances exhibited characteristic signals of BSA-488 primarily between 420 and 470 μm, with substantially weaker signals outside this region (**Figure 4b**). The SERS map obtained after protein transfer showed a spatial distribution comparable to that observed by fluorescence microscopy within the PA gel (**Figure 4c**), indicating that the spatial distribution established during electrophoresis was largely preserved during protein transfer. The spatial profile of the extracted BSA spectral coefficients was used to determine its migration distance and band width (**Figure 4d**). Measurements obtained using three independently fabricated devices showed comparable migration distances of approximately 500 μm, SERS intensities of approximately 2,000 a.u., and protein-band widths of approximately 185 and 95 μm along the long and short axes, respectively (**Figure 4e**). The small variations among the three devices indicate good reproducibility of electrophoretic separation, protein transfer, and SERS detection.

To examine the ability of VesiBlot to distinguish individual components in a protein mixture, we selected three fluorescently labeled model proteins with different molecular masses: IgG-647, BSA-488, and OVA-555. SERS spectra acquired at different migration positions exhibited differences in spectral features and relative band intensities, reflecting variations in local protein composition (**Figure 4f**). Using the reference SERS spectra of the three proteins, their individual spectral contributions were extracted to reconstruct their spatial distributions. The resulting SERS maps agreed well with the fluorescence images obtained using conventional scWB (**Figure 4g**). The migration distances of IgG, BSA, and OVA were approximately 280, 490, and 600 μm, respectively, with corresponding band widths of approximately 120, 185, and 225 μm (**Figure 4h**). Notably, BSA and OVA exhibited partially overlapping spatial distributions because the difference in their migration distances was smaller than their individual band widths. Despite this overlap, the individual contributions of BSA-488 and OVA-555 could be distinguished based on their distinct SERS spectral signatures. These results demonstrate that spectral discrimination complements electrophoretic separation when individual components are not fully spatially resolved.

At low protein copy numbers, conventional intensity-based SERS quantification becomes challenging because the measured intensity depends strongly on the local electromagnetic enhancement and the spatial distribution of protein molecules on the substrate. To reduce the influence of these intensity fluctuations, we incorporated a digital SERS approach, in which individual SERS measurements are classified as positive (1) or negative (0) events according to a predefined detection criterion. Protein abundance is then estimated from the number of positive events rather than the magnitude of the SERS signals. This counting-based approach has previously been shown to improve SERS quantification at ultralow analyte concentrations.[38-40]

Representative digital SERS maps were obtained at nominal BSA-488 loading levels of 500, 300, 200, 30, and 10 copies per microwell (**Figure 4i**). As the number of loaded protein molecules decreased, the number of positive SERS events within the expected electrophoretic migration region gradually decreased. Positive SERS events remained detectable at a nominal loading level of 10 copies per microwell. To compare analog and digital SERS quantification, the measured SERS intensities and digital SERS counts were plotted as functions of the nominal BSA copy number (**Figures 4j and 4k**). The analog SERS response exhibited a relatively weak dependence on protein copy number, particularly below 100 copies per microwell. In contrast, the digital SERS counts increased approximately linearly with protein copy number over the investigated range of 10–500 copies per microwell. A similar linear dependence was observed in the low-copy-number region of 10–100 copies per microwell (**Figure 4k**, bottom). The digital SERS approach reduces the dependence of protein quantification on fluctuations in individual SERS intensities by assigning equal weight to each positive event. In combination with efficient protein recovery and preserved spatial confinement during active transfer, digital SERS enables protein detection and quantitative analysis at low copy numbers. This is particularly important for protein profiling of individual sEVs, in which specific proteins may be present at only a few tens of copies per vesicle.[41]

## Reference-guided identification and quantitative profiling of EV-associated proteins

The preceding experiments used fluorescently labeled model proteins to characterize protein transfer, electrophoretic separation, and low-copy-number detection. Fluorescence microscopy provided an independent means of visualizing protein transport and validating the spatial distributions obtained by SERS. To extend the platform to label-free protein identification, we next examined the intrinsic SERS fingerprints of unlabeled EV-associated proteins. Although electrophoretic separation reduces the complexity of protein mixtures, proteins with similar electrophoretic mobilities may occupy overlapping spatial regions. Consequently, SERS spectra acquired at individual measurement positions may contain contributions from multiple proteins and experimental background components. To address this challenge, we developed a two-stage deep learning-based spectral analysis framework that integrates protein-specific reference spectrum extraction with reference-guided spectral decomposition (**Figure 5a**). In the first stage, concentration-dependent SERS measurements of individual protein standards were used to extract protein-specific reference spectra. The measured spectrum at each concentration was modeled as a linear combination of an unknown protein spectrum and an experimentally measured background spectrum. Two parallel residual networks were jointly optimized to recover the common protein spectrum and estimate the concentration-dependent protein and background coefficients, respectively. By minimizing the reconstruction error across multiple protein concentrations, the model distinguishes protein-associated spectral features from background contributions. In the second stage, the extracted protein reference spectrum and experimentally measured background spectrum were treated as fixed spectral components to decompose spatially resolved SERS spectra of complex protein mixtures. The remaining spectral contributions were represented by an unknown composite spectrum. The extracted coefficients of each target protein at different measurement positions were subsequently used to reconstruct its electrophoretic profile. This two-stage framework therefore separates the recovery of protein-specific spectral fingerprints from the identification and spatial profiling of individual proteins in complex biological samples.

Six EV-associated proteins, CD63, Hsp70, ALIX, EpCAM, vimentin, and PD-L1, were selected to evaluate the spectral analysis framework. Representative concentration-dependent SERS spectra exhibited variations in spectral features and relative band intensities arising from changes in the contributions of the protein and background components (**Figure 5b**). Following spectral extraction, the recovered reference spectra of the six proteins exhibited distinct vibrational fingerprints despite sharing several characteristic SERS peaks (**Figure 5c**). Principal component analysis (PCA) showed six distinguishable clusters, with the first two principal components accounting for 28.9% and 20.2% of the total variance, respectively (**Figure 5d**). These results demonstrate spectral distinguishability among the six proteins and provide a basis for reference-guided identification of individual protein contributions within mixed SERS spectra.

Using the extracted reference spectra, we reconstructed the spatial distributions of the six proteins following electrophoretic separation (**Figure 5e**). ALIX exhibited the shortest migration distance, followed by Hsp70, Vimentin, EpCAM, PD-L1, and CD63. Although the proteins occupied different migration regions, partial overlap was observed between neighboring protein distributions, particularly those of EpCAM and PD-L1. Such overlap limits protein identification based solely on electrophoretic migration distance. By incorporating the spectral characteristics of individual proteins, VesiBlot enables the reconstruction of component-specific spatial distributions even when the proteins are not fully resolved by electrophoresis.

We then applied this approach to EV lysates containing a substantially more complex mixture of proteins. EVs were lysed, and the released proteins were loaded into the PA gel microwells for electrophoretic separation and subsequent SERS analysis (**Figure 5f**). The spatial distributions of all six target proteins were recovered from the measured SERS spectra using reference-guided spectral extraction (**Figure 5g**). Compared with the spatial profiles obtained from the purified protein mixture, vimentin and PD-L1 exhibited two distinct electrophoretic peaks in the EV lysates. In the current spectral extraction framework, different proteoforms of the same protein are assumed to share sufficiently similar SERS spectral features and are therefore represented by a common protein-specific reference spectrum. Under this assumption, protein association is determined by reference-guided spectral extraction, whereas different molecular forms are distinguished by their electrophoretic migration positions. The observation of spatially separated bands associated with the same protein provides a basis for proteoform-resolved profiling. These results highlight the importance of retaining electrophoretic information, as different molecular forms of the same protein would otherwise contribute to a single protein-level measurement. To examine whether the extracted spectral coefficients reflect changes in protein abundance, we performed measurements at nominal EV loading levels ranging from 1 to $10^4$ EVs per microwell (**Figure 5h**). The extracted coefficients of all six proteins increased with EV loading, although the magnitude and rate of increase differed among the proteins. These differences may arise from variations in vesicular protein abundance and protein-specific SERS responses. Therefore, direct comparison of absolute abundance among different proteins requires individual protein calibration. Nevertheless, the dependence of the extracted coefficients on EV loading supports their use for assessing relative changes in the abundance of individual proteins.

The combination of electrophoretic separation and reference-guided spectral extraction enables the identification of selected proteins within complex EV lysates while retaining information on their electrophoretic migration positions. In addition to protein-level measurements, the observation of multiple electrophoretically resolved species of Vimentin and PD-L1 provides a basis for investigating proteoform heterogeneity in individual EVs, as described in the following sections.

## Protein and proteoform profiling of individual small extracellular vesicles

Following analytical characterization using purified protein standards and protein mixtures, we applied VesiBlot to individual sEVs derived from four head and neck cancer cell lines: HN6, HN12, JHU029, and SCC47. Individual sEVs were loaded into the PA gel microwells, followed by vesicle lysis, electrophoretic protein separation, vertical protein transfer, and SERS measurements (**Figure 6a**). Nanoflow cytometric characterization showed that the isolated sEVs were predominantly distributed between 40 and 120 nm in diameter (**Figure 6b**). SERS spectra acquired at different electrophoretic migration positions exhibited differences in SERS peaks and relative intensities, reflecting variations in local protein composition (**Figure 6c**). Using the reference-guided spectral extraction method described above, we reconstructed the spatial distributions of six EV-associated proteins: EpCAM, Vimentin, PD-L1, Hsp70, CD63, and ALIX (**Figure 6d**). While several proteins were detected within a single migration region, Vimentin and PD-L1 exhibited signals at two distinct electrophoretic migration positions, suggesting the presence of different proteoforms of these proteins.

We first examined the co-expression of Vimentin and PD-L1 in individual sEVs. Vimentin is associated with epithelial–mesenchymal transition and cellular plasticity, whereas PD-L1 is involved in tumor-associated immune regulation.[42,43] The single-sEV distributions revealed distinct protein co-expression patterns across the four cell lines (**Figure 6e**). HN6-, HN12-, and JHU029-derived sEVs contained large double-negative populations, accounting for 45.0%, 49.0%, and 42.4% of the measured sEVs, respectively. In contrast, SCC47-derived sEVs were predominantly Vimentin-positive, comprising 50.0% PD-L1-positive/Vimentin-positive and 40.0% PD-L1-negative/Vimentin-positive sEVs. The overall Vimentin-positive fraction in SCC47-derived sEVs was therefore 90.0%, substantially higher than those in the other three sEV populations. These differences were reflected not only in the prevalence of individual proteins but also in their co-occurrence within individual sEVs. To evaluate the reliability of label-free protein identification by VesiBlot, we independently measured Vimentin and PD-L1 expression in the corresponding sEV populations using antibody-based nanoflow cytometry (**Figure 6f**). Comparison of the four protein co-expression states showed similar population distributions obtained by the two methods across the four cell lines (**Figure 6g**). For example, the double-positive and PD-L1-negative/Vimentin-positive fractions of SCC47-derived sEVs measured by VesiBlot were 50.0% and 40.0%, respectively, compared with 49.2% and 39.4% measured by nanoflow cytometry. Quantitative comparison of the 16 population fractions yielded a Pearson correlation coefficient of 0.971, a concordance correlation coefficient of 0.962, and a Deming regression slope of 0.868 (**Figure 6h**). Although differences were observed in individual population fractions, the strong agreement between the two methods supports the reliability of reference-guided SERS spectral extraction for identifying target proteins in complex EV samples without protein-specific antibodies.

We next examined the electrophoretically resolved proteoforms of Vimentin and PD-L1 in individual sEVs. Two species were detected for each protein and designated Vim' and Vim" for Vimentin and PD-L1' and PD-L1" for PD-L1, corresponding to the higher- and lower-apparent-molecular-mass species, respectively. Both proteins undergo extensive post-translational processing. Vimentin is subject to phosphorylation, glycosylation, ubiquitination, acetylation, SUMOylation, and citrullination,[44,45] whereas N-linked glycosylation of PD-L1 can shift its apparent molecular mass from approximately 33 kDa to 45–55 kDa.[46,47] Such modifications, together with other protein processing events, may contribute to the observed differences in electrophoretic mobility. Here, we distinguish the detected species as electrophoretically resolved proteoforms without assigning them to specific biochemical modifications. Representative spatial maps show that individual sEVs contained either Vim' or Vim" alone or both proteoforms (**Figure 6i**). The single-sEV distributions of the two Vimentin proteoforms differed considerably between HN6 and SCC47 (**Figure 6j**). In HN6-derived sEVs, 66.0% were negative for both proteoforms and only 8.6% were positive for both. In contrast, the double-negative fraction decreased to 10.0% in SCC47-derived sEVs, while the double-positive fraction increased to 47.6%. A further 35.8% of SCC47-derived sEVs were positive only for Vim", indicating that the higher prevalence of Vimentin in SCC47-derived sEVs was largely associated with Vim"-containing states. Differences in proteoform composition were also observed between sEV populations with similar overall Vimentin positivity (**Figure 6k**). HN12- and JHU029-derived sEVs exhibited comparable Vimentin-positive fractions of 38.2% and 42.2%, respectively. However, Vim' positivity was substantially higher in HN12-derived sEVs than in JHU029-derived sEVs (35.8% versus 13.0%), whereas Vim" positivity showed the opposite trend (22.4% versus 40.8%). In particular, the Vim'-negative/Vim"-positive fraction accounted for 29.2% of JHU029-derived sEVs but only 2.4% of HN12-derived sEVs. Thus, similar overall protein positivity can arise from considerably different proteoform compositions, a distinction that would not be captured by measurements of total Vimentin alone.

PD-L1 exhibited a different pattern of proteoform heterogeneity. Representative spatial maps revealed individual sEVs containing distinct combinations of PD-L1' and PD-L1" (**Figure 6l**). Compared with HN6-derived sEVs, SCC47-derived sEVs contained a larger population positive for both PD-L1 proteoforms (31.8% versus 17.6%) (**Figure 6m**). Across the four cell lines, the double-negative fractions were 64.0%, 77.0%, 68.0%, and 46.0% for HN6, HN12, JHU029, and SCC47, respectively, whereas the corresponding double-positive fractions were 17.6%, 14.2%, 18.6%, and 31.8% (**Figure 6n**). Among PD-L1-positive sEVs, approximately 49-62% contained both resolved proteoforms, compared with 25-53% among Vimentin-positive sEVs. Whereas Vimentin exhibited substantial variation in proteoform composition across the four sEV populations, PD-L1 consistently exhibited a high degree of proteoform co-occurrence.

The agreement with nanoflow cytometry supports the use of VesiBlot for label-free protein profiling of individual sEV populations, while the electrophoretic separation dimension provides additional information on proteoform composition. In particular, the differences in Vimentin proteoform distributions between HN12- and JHU029-derived sEVs demonstrate that protein-level measurements alone do not fully describe vesicular molecular heterogeneity.

## Protein and proteoform profiling of individual large oncosomes

We next extended VesiBlot to individual LOs derived from the same four head and neck cancer cell lines to examine differences in protein and proteoform composition between distinct EV populations (**Figure 7a**). Representative bright-field and fluorescence microscopy images show individual particles within the isolated LO preparations (**Figure 7b**). The particle diameters ranged from approximately 1 to 10 μm, with the highest frequency observed near 4-5 μm (**Figure 7c**), consistent with the characteristic size range of LOs.

Five proteins, cytokeratin 18 (CK18), caveolin-1 (CAV-1), PD-L1, EpCAM, and Vimentin, were selected for individual-LO profiling. CK18 and CAV-1 are LO-associated proteins, whereas PD-L1, EpCAM, and Vimentin were selected to characterize protein expression associated with immune regulation and epithelial and mesenchymal phenotypes. The individual-LO protein profiles revealed considerable variation in protein abundance, even among LOs derived from the same cell line (**Figure 7d**). The relative protein intensities also differed across the four LO populations (**Figure 7e**). PD-L1 intensity was highest in JHU029-derived LOs, approximately threefold higher than those measured in the other three populations. EpCAM intensity was highest in HN12, followed by HN6, with lower intensities in JHU029 and SCC47. Vimentin intensities were relatively similar in HN6, HN12, and SCC47 but lower in JHU029. CK18 intensities were higher in HN6 and HN12 than in JHU029 and SCC47. Thus, the differences among LO populations were dependent on the individual protein rather than reflecting a uniform increase or decrease in protein abundance.

Single-LO measurements further revealed distinct Vimentin and PD-L1 co-expression patterns (**Figures 7f** and **7g**). The Vimentin-positive fractions were relatively similar across HN6-, HN12-, JHU029-, and SCC47-derived LOs (45.4%, 52.2%, 40.1%, and 50.7%, respectively), whereas PD-L1 positivity varied from 29.9% in HN6 to 48.8% in JHU029. Despite the relatively high prevalence of individual proteins, only 7.1–10.7% of LOs were positive for both Vimentin and PD-L1. JHU029-derived LOs contained the largest PD-L1-positive/Vimentin-negative population (40.7%), whereas HN12-derived LOs contained the largest Vimentin-positive/PD-L1-negative population (42.4%). Comparison with the corresponding sEV populations revealed substantial differences in protein co-expression between the two EV populations. The most pronounced difference was observed in SCC47-derived EVs, for which the Vimentin-positive fraction decreased from 90.0% in sEVs to 50.7% in LOs, while the double-positive fraction decreased from 50.0% to 10.7%. In contrast, JHU029-derived LOs exhibited a higher PD-L1-positive fraction than the corresponding sEVs (48.8% versus 32.0%). These observations indicate that the protein co-expression patterns of sEVs are not necessarily conserved in LOs derived from the same parental cells.

We further examined the distributions of electrophoretically resolved Vimentin and PD-L1 proteoforms in individual LOs. Representative measurements of HN6-derived LOs revealed four distinct Vimentin proteoform states, including LOs containing either Vim' or Vim" alone, both proteoforms, or neither (**Figure 7h**). The relative proportions of these states differed across the four LO populations (**Figure 7i**). Although HN6- and HN12-derived LOs exhibited relatively similar overall Vimentin-positive fractions (45.2% and 52.0%, respectively), their proteoform compositions differed substantially. Vim' positivity decreased from 38.4% in HN6 to 28.6% in HN12, whereas Vim" positivity increased from 20.4% to 44.2%. In particular, the Vim'-negative/Vim"-positive fraction increased from 6.8% in HN6 to 23.4% in HN12. These differences would not be apparent from measurements of overall Vimentin positivity alone.

For PD-L1, the fractions of LOs positive for both proteoforms were 8.6%, 13.0%, 14.8%, and 10.0% for HN6, HN12, JHU029, and SCC47, respectively (**Figure 7j**). JHU029-derived LOs exhibited the highest overall PD-L1 positivity (48.2%), consistent with the higher PD-L1 signal intensity observed in **Figure 7e**. Among PD-L1-positive LOs, approximately 28-34% contained both resolved proteoforms, compared with 49–62% in the corresponding sEV populations. Thus, PD-L1-positive LOs were more frequently characterized by the presence of only one of the two resolved proteoforms.

Differences between sEVs and LOs were also evident in Vimentin proteoform composition. In SCC47-derived EVs, the prevalence of Vim" decreased from 83.4% in sEVs to 25.2% in LOs, accompanied by a decrease in the double-positive fraction from 47.6% to 15.2%. In contrast, HN12-derived LOs exhibited higher Vim" positivity than the corresponding sEVs (44.2% versus 22.4%). The differences between sEVs and LOs are therefore not limited to overall protein abundance or positivity but also involve the relative prevalence and co-occurrence of individual proteoforms. Whether these differences arise from distinct vesicle biogenesis pathways or selective incorporation of protein molecular forms remains to be established. To further examine the relationship between vesicular protein composition and cellular origin, we subsequently compared the protein and proteoform distributions of sEVs and LOs with those of their parental cells.

## Comparative protein and proteoform profiling of cells, LOs, and sEVs

To examine the relationship between vesicular protein composition and that of their parental cells, we compared Vimentin and PD-L1 protein and proteoform profiles across cells, LOs, and sEVs derived from the four head and neck cancer cell lines. The protein profiles of individual parental cells were obtained using conventional scWB. HN6, HN12, and JHU029 cells exhibited relatively large Vimentin/PD-L1 double-positive populations, accounting for 34.0%, 37.6%, and 42.6% of the measured cells, respectively (**Figure 8a**). In contrast, SCC47 cells were predominantly double-negative (57.7%), with only 4.1% positive for both proteins. This expression pattern differed considerably from that of SCC47-derived sEVs, which exhibited the highest Vimentin/PD-L1 double-positive fraction among the four sEV populations (**Figure 6e**).

Comparison of proteoform-state distributions further revealed differences among parental cells, LOs, and sEVs (**Figure 8b**). For HN6, HN12, and JHU029, parental cells generally contained larger populations positive for both Vimentin or both PD-L1 proteoforms than their corresponding LOs and sEVs. In contrast, SCC47-derived sEVs exhibited a higher prevalence of Vimentin proteoform-positive states than their parental cells and LOs, particularly the Vim'-negative/Vim"-positive and double-positive states. These differences were further visualized by t-distributed stochastic neighbor embedding (t-SNE) using the four normalized proteoform signals (Vim', Vim", PD-L1', and PD-L1"). Although the three populations partially overlapped in the reduced-dimensional feature space, cells, LOs, and sEVs exhibited distinct distributions (**Figure 8c**), suggesting differences in their combined proteoform profiles.

To further examine these differences, we quantified the overall Vimentin/PD-L1 co-positive fractions and the co-positive fractions of all four pairwise combinations of their resolved proteoforms (**Figure 8d**). Overall co-positivity was defined as the detection of at least one proteoform of each protein. For HN6, HN12, and JHU029, the overall co-positive fractions were considerably higher in parental cells (34.0-42.6%) than in sEVs (10.6-16.6%) and LOs (7.1-9.8%). However, SCC47 exhibited the opposite pattern, with an overall co-positive fraction of 50.0% in sEVs, compared with 4.1% in parental cells and 10.7% in LOs. For the proteoform comparisons, Vimentin and PD-L1 records were paired by their original row order, and a pair was counted as co-positive when both indicated proteoforms met their respective thresholds. SCC47-derived sEVs had higher co-positive fractions across all four proteoform combinations (33.0-47.8%) than their parental cells (3.9-5.8%). At the total-protein level, LOs exhibited double-positive fractions of 7.1–10.7% across the four cellular sources.

The proteoform-specific measurements also revealed differences in the relative co-occurrence of individual molecular forms. For example, among JHU029 cells, the co-positive fraction of Vim" and PD-L1" was 47.4%, compared with 30.0% for Vim' and PD-L1'. A similar difference was observed in JHU029-derived sEVs (21.6% vs. 13.0%), although both fractions were lower than those in the parental cells. In contrast, SCC47-derived sEVs exhibited the highest co-positive fraction for Vim' and PD-L1' (47.8%). These results indicate that differences between vesicular populations involve not only the presence of individual proteins but also the combinations of their constituent proteoforms.

The protein and proteoform profiles of EVs therefore do not simply reproduce those of their parental cells. The different distributions observed between sEVs and LOs derived from the same cell line suggest that protein molecular forms may be differentially distributed during the formation of distinct EV populations. However, whether these differences arise from selective protein incorporation, proteoform-specific sorting, or distinct vesicle biogenesis pathways requires further investigation. By resolving individual proteoforms in addition to overall protein expression, VesiBlot provides molecular information that is not accessible through conventional protein-level measurements alone.

In this study, we developed VesiBlot, a label-free platform for protein and proteoform profiling of individual extracellular vesicles by integrating microscale electrophoresis with surface-enhanced Raman spectroscopy. Electrically driven vertical protein transfer enables efficient protein recovery while preserving electrophoretic resolution, and the combination of digital SERS and deep learning-based spectral extraction addresses the challenges of low protein abundance and spectral overlap in complex biological samples. Application of VesiBlot to individual small extracellular vesicles and large oncosomes derived from four head and neck cancer cell lines revealed distinct patterns of protein abundance, co-occurrence, and proteoform composition. In particular, the electrophoretically resolved molecular forms of vimentin and PD-L1 exhibited different distributions across vesicle populations, even when their overall protein positivity was comparable. Comparison with parental cells further revealed that vesicular protein and proteoform profiles do not necessarily reflect those of their cellular origin. These findings highlight the importance of resolving protein heterogeneity beyond total protein abundance. By combining electrophoretic separation with intrinsic molecular fingerprinting, VesiBlot provides a complementary analytical approach for investigating EV molecular heterogeneity, with potential applications in understanding vesicle biogenesis, protein cargo sorting, and disease-associated molecular alterations.

# METHODS

**Ethical statement.** This research complies with all relevant ethical regulations. Human head and neck cancer cell lines used in this study were obtained from established research sources and collaborators as de-identified laboratory materials. No identifiable human participant information was accessed by the authors. Accordingly, these materials were handled in accordance with institutional policies for research use of de-identified human-derived biological materials.

**Cell culture.** Human head and neck cancer (HNC) cell lines, HN6 and HN12 cells, were a kind gift from Dr. Andrew Yeudall (Augusta University, Augusta, GA); JHU029 cells were obtained from Dr. David Sidranski at Johns Hopkins University (Baltimore, MD), and UM-SCC-47 (SCC47) cells were kindly provided by Dr. Georgia Chen at Emory University, (Atlanta, GA). All cell lines were used for experiments before passage 10 and cultured in the Dulbecco’s Modified Eagle Medium (DMEM, high glucose, Thermo Fisher Scientific, 11965092) or RPMI-1640 medium (Thermo Fisher Scientific, 11875093) supplemented with 10% (v/v) fetal bovine serum (FBS, Thermo Fisher Scientific, A5670701), 0.1 mM non-essential amino acids solution (NEAA, Thermo Fisher Scientific, 11140050), and 1% (v/v) penicillin–streptomycin solution (Thermo Fisher Scientific, 15140122). Cells were dissociated using 0.05% trypsin-EDTA (Thermo Fisher Scientific, 25300054) or 0.25% trypsin-EDTA (Thermo Fisher Scientific, 25200072) at 37 °C for 5 min. Cells were centrifuged at 300 × g for 3 minutes, and an appropriate amount of PBS was added to achieve a concentration of approximately one million cells per milliliter, cell concentration was determined by using an automated cell counter (Countess, Thermo Fisher Scientific).

**Large oncosome isolation.** LOs were isolated from conditioned medium by differential centrifugation. HN6, HN12, JHU029, and SCC47 cells were cultured until approximately 70–80% confluence. Cells were gently washed with PBS, and the culture medium was replaced with FBS-free medium. Conditioned medium was collected after 48 h and maintained on ice during processing. The collected medium was first centrifuged at 2,800 × g for 10 min at 4 °C to remove intact cells and cellular debris. The resulting supernatant was carefully transferred to new centrifuge tubes and centrifuged at 10,000 × g for 30 min at 4 °C to pellet large extracellular vesicles. The 10,000 × g pellet was gently resuspended in cold PBS and centrifuged again at 10,000 × g for 30 min at 4 °C for washing. The final pellet, designated as the large EV/LO-enriched fraction, was resuspended in PBS and used for subsequent characterization and molecular analyses.

**Small extracellular vesicle isolation.** For comparison, the supernatant remaining after the 10,000 × g centrifugation was further ultracentrifuged at 100,000 × g for 60 min at 4 °C using an Optima XPN-100 ultracentrifuge equipped with an SW41Ti rotor (Beckman Coulter) to obtain an sEV-enriched fraction. The resulting pellet was resuspended in PBS and used as a comparison fraction for downstream analyses.

**Silver nanorod (AgNR) array fabrication.** AgNR arrays were prepared by the oblique angle deposition as previously described.[33-36] Briefly, clean glass slides (0.5 inch × 0.5 inch) were loaded into a vacuum deposition chamber with the substrate normal antiparallel to the incident vapor direction. Firstly, two layers of 20 nm Ti film (titanium pellets, Kurt J. Lesker, 99.995%) and 200 nm Ag film (silver pellets, Kurt J. Lesker, 99.99%) were deposited in sequence at a rate of 0.2 nm/s and 0.3 nm/s, respectively. Then, the substrate normal was rotated to 86° relative to the incident vapor direction, and a thickness of 2000 nm Ag film was then deposited at a rate of 0.3 nm/s to fabricate the arrayed AgNRs. The entire evaporation process was conducted under a high vacuum condition ($< 3 \times 10^{-6}$ Torr). This SERS substrate can produce very high SERS enhancement with spectra variation less than 10%.[48,49]

**AgNR-$SiO_2$ core-shell arrays fabrication.** To prevent the chemical degradation of AgNR in buffer solution, a very thin layer (~ 2 nm) of dense silica shell was uniform coated on the AgNRs. The silica shell growth conditions with desired thickness were previously reported.[50] In this study, AgNR arrays were immerged into a homogeneous mixture composed of 30 mL of ethanol (EtOH; Sigma-Aldrich, 95%), 4 mL of $H_2O$, and 500 μL of tetraethylorthosilicate (TEOS; Alfa Aesar, 99.9%) for 20 min under stirring. Once 560 μL of ammonium hydroxide (J. T. Baker, 28.0 - 30.0 wt.%) was added into the mixture, the reaction was initiated. The shell thickness was controlled by the hydrolysis time of TEOS after the accession of alkaline. The AgNR arrays were removed from the reaction solution after 5 min, followed by water rinsing and $N_2$ drying. Subsequently, a PDMS layer with arrayed small wells (4 wells, with the well diameter of 4 mm, well depth of 1 mm) was molded on the AgNR@$SiO_2$ array to restrict the effective sensing areas,[48] referred to as AgNR@$SiO_2$ wells. According to our previous study [50], the thickness of $SiO_2$ was $1.9 \pm 0.4$ nm. Scanning electron microscopy (SEM) image and energy dispersive spectrometry (EDS) analysis of AgNR@$SiO_2$ array were obtained by using a field emission scanning electron microscopy (S-4800, Hitachi, Japan) equipped with an Oxford INCA-350 energy dispersive X-ray microanalysis system operating at 8 kV.

**Design and fabrication of polyacrylamide gel microwell arrays.** Polyacrylamide (PA) gel slides containing microwell arrays were fabricated using SU-8-patterned silicon molds, following our previous work.[8] Three microwell diameters were designed for different experimental applications:

9 μm for individual LO and sEV profiling, 30 μm for analytical characterization using model proteins (OVA-555, BSA-488, and IgG-647), and 60 μm for single-cell western blotting. The 30-μm microwell array consisted of 2,500 microwells, each with a depth of 50 μm. The microwell-to-microwell spacing was 1,000 μm and 300 μm along the x and y directions, respectively.

Fabrication of the polyacrylamide gel layer is based on a developed protocol.[51] An 8%T PA gel precursor solution was prepared by mixing 30% acrylamide/bis-acrylamide (29:1; Sigma-Aldrich, A3574), benzophenone methacrylamide (BP-APMA; CAS 1706951-11-2; Raybow USA, Brevard, NC, USA), 1× Tris–glycine buffer (Sigma-Aldrich, T4904), and deionized water. Following degassing, ammonium persulfate (0.08% (w/v); Sigma-Aldrich, A3678) and tetramethylethylenediamine (TEMED, 0.08% (v/v); Sigma-Aldrich, T9281) were added to initiate polymerization. The precursor solution was cast between the SU-8-patterned silicon mold and a silanized glass slide and polymerized for approximately 20 min at room temperature. The resulting PA gels were carefully released from the molds and stored in deionized water until use.

**Passive diffusion of OVA-555.** Alexa Fluor 555-conjugated ovalbumin (OVA-555; Invitrogen, Thermo Fisher Scientific, O34782) was used as a model protein to characterize passive diffusion from the PA gel to the SERS substrate. PA gels with a thickness of approximately 50 μm and containing microwells with a diameter of 30 μm were cut to the desired dimensions and placed onto the AgNR substrate. To characterize time-dependent protein diffusion, 1 μL of OVA-555 solution (2 mg/mL) was applied to the gel surface, and a glass coverslip was placed over the gel to facilitate protein loading into the microwells. After incubation for different durations, the coordinates of the microwells were recorded under a microscope, and the gel was carefully removed. Spatially resolved SERS measurements were performed along a straight line passing through the center of each microwell location and spanning the entire diffusion region. SERS spectra were acquired using a confocal Raman microscope (inVia, Renishaw) equipped with a 633 nm excitation laser. Unless otherwise specified, measurements were performed using a 5× objective, a laser power of 0.7 mW at the sample, and an acquisition time of 10 s per spectrum.

**Electrically driven vertical transfer of model proteins.** Three fluorescently labeled model proteins, Alexa Fluor 555-conjugated ovalbumin (OVA-555; Invitrogen, Thermo Fisher Scientific, O34782), Alexa Fluor 488-conjugated bovine serum albumin (BSA-488; Invitrogen, Thermo Fisher Scientific, A13100), and Alexa Fluor 647-conjugated goat anti-rabbit IgG (IgG-647; Invitrogen, Thermo Fisher Scientific, A-21244), were used to characterize electrically driven protein transfer, electrophoretic separation, and low-copy-number SERS detection. Fluorescence labeling enabled complementary visualization of protein transport and spatial distributions within the PA gel. PA gels with a thickness of 50 μm and containing microwells with a diameter of 30 μm were placed onto AgNR@$SiO_2$ substrates. The model proteins were individually prepared in lysis buffer and loaded into the microwells, with OVA-555 at 5 μg/mL for active transfer characterization. Potential differences of 1, 2, and 3 V were applied perpendicular to the gel surface to drive proteins vertically toward the underlying SERS substrate. Transfer durations ranging from 10 s to 10 min were investigated. Based on preliminary characterization, a transfer condition of 3 V for 30 s was selected for subsequent model-protein experiments. Following transfer, the PA gel was carefully removed, and spatially resolved SERS measurements were performed directly on the substrate. Reference SERS spectra of the corresponding fluorescently labeled proteins were collected for spectral extraction and quantitative analysis.

**Single-cell western blotting.** For single-cell protein profiling of human head and neck cancer cell lines, microwell-arrayed PA gels were equilibrated in PBS before cell loading. A cell suspension (~$1 \times 10^6$ cells/mL) was applied to the gel surface and allowed to settle for approximately 10 min to facilitate gravitational loading of individual cells into the microwells. Excess cells were removed by gentle rinsing with PBS. The loaded gel was transferred to the electrophoresis apparatus and contacted with preheated lysis buffer at 55 °C. The lysis buffer (2× RIPA-like buffer) contained 1.0% (w/v) SDS (Sigma-Aldrich, L3771), 0.50% (w/v) sodium deoxycholate (Sigma-Aldrich, D6750), 0.10% (v/v) Triton X-100 (Sigma-Aldrich, T8787), 0.5× Tris-glycine, and 6.0 M urea (36.0% (w/v); Sigma-Aldrich, U5128) in DI water. Cells were lysed in situ for 30 s, and the released proteins were electrophoretically separated at 240 V/cm for 15 s. Immediately after electrophoresis, the separated proteins were immobilized within the BP-APMA-containing PA gel by UV-mediated photocapture (350–360 nm, approximately 1.8 J/$cm^2$, 45 s). The gels were subsequently washed with Tris-buffered saline containing Tween-20 (TBST; Sigma-Aldrich, 524753) for 30 min to remove residual buffer, detergents, and unbound cellular components.

For fluorescence-based immunodetection, primary antibodies against vimentin (Abcam, clone EPR3776, ab193555) and PD-L1 (Abcam, clone SP142, ab236238) were diluted 1:50 in TBST containing 2% (w/v) BSA (Sigma-Aldrich, A2153). The gels were incubated with the primary antibodies for 2 h at room temperature or overnight at 4 °C, followed by three 60-min washes with TBST. Alexa Fluor Plus-conjugated donkey anti-rabbit secondary antibodies (Invitrogen, Thermo Fisher Scientific, A32790) were diluted 1:100 in TBST containing 2% (w/v) BSA and incubated with the gels for 1 h at room temperature. The gels were subsequently washed three times with TBST for 60 min each, desalted in DI water, and dried under a gentle stream of nitrogen before fluorescence imaging. Protein-associated fluorescence signals were quantified from electrophoretic band intensity profiles at the single-cell level.

**VesiBlot analysis of individual large oncosomes.** Individual LOs were analyzed using PA gels containing 9-μm-wide microwells. The LO suspension was applied to the microwell array, and excess particles were removed by gently rinsing the gel surface with PBS. The loaded LOs were lysed for 30 s at 55 °C using the same lysis/electrophoresis buffer described for single-cell western blotting. The released proteins were separated by in-plane electrophoresis at 240 V/cm for 15 s. Following separation, a potential difference of 3 V was applied perpendicular to the gel surface for 30 s to drive the separated proteins vertically onto the underlying $AgNR@SiO_2$ substrate. The PA gel was subsequently removed, and spatially resolved SERS spectra were acquired using a confocal Raman microscope (inVia, Renishaw) equipped with a 785 nm excitation laser. Unless otherwise specified, measurements were performed using a 50× objective, a laser power of 1.7 mW at the sample, and an acquisition time of 10 s per spectrum. The acquired spectra were analyzed using reference-guided spectral extraction to reconstruct protein-specific electrophoretic profiles.

**VesiBlot analysis of sEV lysates and individual sEVs.** For protein profiling of sEV lysates, sEVs were lysed before loading into the PA gel microwells. The lysates were diluted to nominal loading levels ranging from 1 to $10^4$ EV equivalents per microwell. The released proteins were separated by in-plane electrophoresis and subsequently transferred vertically onto the $AgNR@SiO_2$ substrate at 3 V for 30 s for spatially resolved SERS measurements.

For individual-sEV protein profiling, sEV suspensions were diluted to the desired particle concentration and applied to PA gels containing 9-μm-wide microwells. A glass coverslip was placed over the gel to facilitate vesicle loading. The loaded sEVs were incubated in lysis buffer for 5 min, followed by in-plane electrophoretic separation of the released proteins. The separated proteins were transferred vertically onto the underlying $AgNR@SiO_2$ substrate at 3 V for 30 s. Following removal of the PA gel, spatially resolved SERS spectra of EV lysates and individual sEVs were acquired under the same measurement conditions described for individual LOs and analyzed using reference-guided spectral extraction to reconstruct protein-specific electrophoretic profiles.

**Nanoflow cytometry.** sEVs were characterized using a NanoAnalyzer nanoflow cytometer (NanoFCM, Nottingham, UK). For fluorescence-based protein profiling, sEV suspensions were diluted in PBS to $\sim 2 \times 10^{10}$ particles/mL. For each staining reaction, 45 μL of the diluted sEV suspension was mixed with 5 μL of fluorophore-conjugated antibody against CD63, PD-L1, EpCAM, or vimentin. Antibody concentrations were individually optimized to maximize the separation of fluorescence-positive events from unstained and antibody-only controls while minimizing interference from fluorescent antibody aggregates. Following antibody incubation, samples were diluted with particle-free PBS to an appropriate concentration for nanoflow cytometric measurements. Particle concentration and size distribution were determined from side-scatter signals using the corresponding concentration and silica-nanosphere calibration standards. Unstained sEV samples, PBS blanks, and antibody-only controls were analyzed in parallel to establish background signals and fluorescence thresholds. Fluorescence-positive particles were defined as individual events with fluorescence intensities exceeding the corresponding control threshold, and marker-positive fractions were calculated as the percentage of positive events relative to the total detected particle population.

**Imaging flow cytometric characterization of large oncosomes.** LO-enriched fractions were characterized using an ImageStreamX Mk II imaging flow cytometer (Cytek Amnis). Samples were fluorescently labeled with FITC-conjugated anti-CK18, Pacific Blue-conjugated anti-EpCAM, PE-conjugated anti-PD-L1, and Alexa Fluor 647-conjugated anti-vimentin antibodies. Unstained and single-color controls were prepared for background determination and fluorescence compensation. Image acquisition was performed using INSPIRE software with a 60× objective at a low acquisition rate to maximize imaging sensitivity and image quality. Approximately 10,000 events were acquired per sample. Bright-field images and side-scatter (SSC) signals were collected in channels 1 and 6, respectively, with SSC measured using a 785 nm laser. Fluorescence signals from CK18 (FITC), EpCAM (Pacific Blue), PD-L1 (PE), and vimentin (Alexa Fluor 647) were collected, respectively. Laser powers were optimized using fully stained samples to achieve sufficient fluorescence intensity without detector saturation. Identical acquisition settings were maintained across all samples.

For LO size characterization, 1 μm size-reference beads were analyzed under the same acquisition conditions to establish the lower size boundary of the LO-enriched population. Particle diameters and areas were determined from bright-field images. Raw image files were processed using IDEAS software (version 6.2). Out-of-focus events were excluded using the Gradient RMS feature, followed by gating based on bright-field area and aspect ratio to exclude debris, aggregates, and coincident events. Individual particles were subsequently gated according to their size and morphology to identify the LO-enriched population.

Fluorescence intensities of CK18, EpCAM, PD-L1, and vimentin were quantified within the corresponding image masks. Background fluorescence was determined using negative controls, and spectral spillover between fluorescence channels was corrected using a compensation matrix generated from single-color controls. Particle size distributions, marker-specific fluorescence intensities, positive fractions, and protein co-occurrence patterns were determined for each LO population. Median fluorescence intensities were used to characterize relative protein abundance. Identical acquisition, compensation, image-processing, and gating procedures were applied across all experimental groups to ensure comparability.

**Neural network-based spectral extraction and VesiBlot protein profiling.** The spectral analysis comprised two sequential stages. First, protein-associated SERS reference spectra were recovered from concentration-dependent measurements of individual protein standards by separating the protein and background contributions. Second, the extracted protein spectra were used as fixed spectral inputs to decompose spatially resolved SERS spectra of electrophoretically separated proteins from sEVs and LOs. The first stage recovered protein spectral fingerprints, whereas the second stage estimated their spatially dependent spectral coefficients.

**Extraction of protein-specific SERS reference spectra**

For each protein standard, SERS spectra acquired at different concentrations were analyzed using a dual-neural-network spectral decomposition framework. Each measured spectrum was modeled as a linear combination of two spectral components: an unknown protein spectrum and an experimentally measured background spectrum. At concentration level $k$, the mixing model was expressed as

$$I_{\mathrm{mix}}^{(k)}(\Delta\nu) = a_k f(\Delta\nu) + b_k I_{\mathrm{bg}}(\Delta\nu) + \varepsilon_k(\Delta\nu), \tag{1}$$

where $\Delta\nu$ is the Raman shift, $f(\Delta\nu)$ is the unknown protein spectrum, $I_{\mathrm{bg}}(\Delta\nu)$ is the known background spectrum, $a_k$ and $b_k$ are the protein and background coefficients, respectively, and $\varepsilon_k(\Delta\nu)$ accounts for noise and deviations from the mixing model. Within each set of concentration levels analyzed jointly, the shapes of the two component spectra were assumed to remain approximately invariant, while their coefficients varied with concentration. The background spectrum was held fixed throughout the extraction.

Two neural networks consisting of multilayer perceptrons and residual blocks were jointly optimized to estimate the unknown protein spectrum and the two concentration-dependent coefficients. The spectrum-prediction network $F_\theta$ recovered the protein spectrum from the Raman-shift coordinate:

$$\hat{f}(\Delta\nu) = F_\theta\big(\boldsymbol{\gamma}_R(\Delta\nu)\big), \tag{2}$$

where $\theta$ denotes the trainable parameters and $\boldsymbol{\gamma}_R$ denotes the Fourier-feature representation. The Raman-shift coordinate was first normalized to $v = (\Delta\nu - \Delta\nu_{\min})/(\Delta\nu_{\max} - \Delta\nu_{\min})$ and encoded as

$$\boldsymbol{\gamma}_R(\Delta\nu) = [v, \sin(\pi v), \cos(\pi v), \ldots, \sin(2^{R-1}\pi v), \cos(2^{R-1}\pi v)]^{\mathrm{T}}, \tag{3}$$

where $R$ is the Fourier-feature order. This encoding facilitates the representation of localized Raman bands. In parallel, the coefficient-prediction network $G_\phi$ mapped the normalized concentration coordinate $z_k$ to the corresponding protein and background coefficients:

$$\left(\hat{a}_k, \hat{b}_k\right) = \mathrm{Softplus}\left(G_\phi(z_k)\right), \tag{4}$$

where $\phi$ denotes the trainable parameters. The Softplus activation, $\mathrm{Softplus}(u) = \ln(1 + e^u)$, was applied elementwise to ensure non-negative coefficients. The outputs of the two networks were combined with the fixed background spectrum to reconstruct the measured spectrum:

$$\hat{I}_{\mathrm{mix}}^{(k)}(\Delta\nu) = \hat{a}_k \hat{f}(\Delta\nu) + \hat{b}_k I_{\mathrm{bg}}(\Delta\nu). \tag{5}$$

The network parameters were jointly optimized by minimizing the composite loss

$$\mathcal{L} = \mathcal{L}_{\mathrm{rec}} + \lambda_{\mathrm{neg}}\mathcal{L}_{\mathrm{neg}} + \lambda_{\mathrm{flat}}\mathcal{L}_{\mathrm{flat}}, \tag{6}$$

where the reconstruction loss measures the agreement between the measured and reconstructed spectra:

$$\mathcal{L}_{\mathrm{rec}} = \frac{1}{KP} \sum_{k=1}^{K} \sum_{j=1}^{P} \left[ I_{\mathrm{mix}}^{(k)}(\Delta\nu_j) - \hat{I}_{\mathrm{mix}}^{(k)}(\Delta\nu_j) \right]^2. \tag{7}$$

Here, $K$ is the number of concentration levels included in a fit and $P$ is the number of Raman-shift sampling points. During optimization, the measured mixture and background spectra were multiplied by a common numerical scaling factor $s$. All loss terms were evaluated at this training intensity scale. The non-negativity penalty discouraged negative values of the recovered protein spectrum:

$$\mathcal{L}_{\mathrm{neg}} = \frac{s}{P} \sum_{j=1}^{P} \max\left(0, -\hat{f}(\Delta\nu_j)\right). \tag{8}$$

The flatness-avoidance penalty discouraged convergence toward a featureless spectrum by imposing a minimum local spectral variation:

$$\mathcal{L}_{\mathrm{flat}} = \frac{1}{KP-1} \sum_{j=1}^{KP-1} \max\left(0, \tau_{\mathrm{flat}} - \bar{d}_j\right), \tag{9}$$

where $\bar{d}_j$ is the centered moving average of the squared first differences of the predicted spectrum flattened across the $K$ repeated Raman-shift grids, and $\tau_{\mathrm{flat}}$ is the effective variation threshold. The weights $\lambda_{\mathrm{neg}}$ and $\lambda_{\mathrm{flat}}$ control the two regularization terms.

After optimization, the recovered protein spectrum was retained as the reference spectrum $I_p^{\mathrm{ref}}(\Delta\nu)$ for protein $p$. The procedure was applied independently to each of the $N$ protein standards to construct the reference spectral library:

$$\mathcal{D}_{\mathrm{ref}} = \{I_1^{\mathrm{ref}}(\Delta\nu), I_2^{\mathrm{ref}}(\Delta\nu), \ldots, I_N^{\mathrm{ref}}(\Delta\nu)\}. \tag{10}$$

These extracted spectra, rather than the original concentration-dependent mixture spectra, were used as the fixed protein reference inputs in the subsequent analysis.

## Reference-guided spectral decomposition of protein mixtures

Following electrophoretic separation and transfer of proteins from sEVs and LOs onto the SERS substrate, spectra were collected at multiple positions along the electrophoretic migration direction. Because electrophoretic bands may overlap, a measured spectrum can contain contributions from multiple proteins in addition to the experimental background. To extract the spatial profile of an individual target protein, its reference spectrum obtained in the first stage was treated as a known component, in the same manner as the experimentally measured background spectrum. The remaining spectral contributions were represented by an unknown composite spectrum.

For target protein $p$, the measured spectrum at migration distance $x$ was modeled as

$$I_{\mathrm{mix}}(x, \Delta\nu) = \hat{I}_{\mathrm{mix},p}(x, \Delta\nu) + \varepsilon_p(x, \Delta\nu), \tag{11}$$

with the reconstructed mixture defined as

$$\hat{I}_{\mathrm{mix},p}(x, \Delta\nu) = a_p(x) I_p^{\mathrm{ref}}(\Delta\nu) + b_p(x) I_{\mathrm{bg}}(\Delta\nu) + c_p(x) f_{\mathrm{other},p}(\Delta\nu), \tag{12}$$

where $I_p^{\mathrm{ref}}(\Delta\nu)$ and $I_{\mathrm{bg}}(\Delta\nu)$ are the fixed target protein and experimental background spectra, respectively, and $f_{\mathrm{other},p}(\Delta\nu)$ is the unknown composite spectrum representing non-target contributions. The coefficients $a_p(x)$, $b_p(x)$ and $c_p(x)$ describe the position-dependent contributions of the corresponding components, and $\varepsilon_p(x, \Delta\nu)$ is the residual. The composite spectral shape was assumed to be shared across the spatial positions included in each fit.

Unlike the first stage, in which the target protein spectrum was unknown, both the target protein and experimental background spectra were held fixed in this stage. Only the composite spectrum and the position-dependent coefficients were estimated. The decomposition was formulated by minimizing the reconstruction error across the measured positions:

$$\min_{a_p, b_p, c_p, f_{\mathrm{other},p}} \mathcal{L}_{\mathrm{rec},p}, \tag{13}$$

where

$$\mathcal{L}_{\mathrm{rec},p} = \frac{1}{MP} \sum_{i=1}^{M} \sum_{j=1}^{P} \left[ I_{\mathrm{mix}}(x_i, \Delta\nu_j) - \hat{I}_{\mathrm{mix},p}(x_i, \Delta\nu_j) \right]^2, \tag{14}$$

subject to $a_p(x_i), b_p(x_i), c_p(x_i) \geq 0$ and $f_{\mathrm{other},p}(\Delta\nu_j) \geq 0$, where $M$ is the number of spatial measurement positions. The estimated coefficient of the fixed target protein spectrum at each position was retained to construct the spatial coefficient profile:

$$\mathbf{a}_p = \left[ \hat{a}_p(x_1), \hat{a}_p(x_2), \ldots, \hat{a}_p(x_M) \right]. \tag{15}$$

The target-specific decomposition was repeated independently for each protein in the reference library. The resulting profiles were assembled into a spatial coefficient matrix:

$$\mathbf{A} = [\mathbf{a}_1^{\mathrm{T}}, \mathbf{a}_2^{\mathrm{T}}, \ldots, \mathbf{a}_N^{\mathrm{T}}]^{\mathrm{T}} \in \mathbb{R}^{N \times M}. \tag{16}$$

Each row of $\mathbf{A}$ represents the spatial profile of the corresponding target protein-associated signal. These profiles were used to locate electrophoretically resolved protein bands and characterize their relative signal contributions in sEV and LO samples. Multiple separated bands associated with the same protein reference spectrum were considered candidate electrophoretically distinct proteoforms. The extracted coefficients describe spectral contributions; estimation of protein copy numbers requires protein-specific calibration and consistent reference-spectrum scaling.

The network was trained for 1,000 epochs using the Adam optimizer[52] at a constant learning rate of 0.001. The recovery network was implemented in Python 3.11.5 using PyTorch 2.3.1 (CUDA 12.1),[53] with supporting libraries NumPy 1.26.4,[54] SciPy 1.12.0,[55] and Scikit-learn 1.4.1[56] All calculations were performed on the Georgia Advanced Computing Resource Center at the University of Georgia, using GPU nodes equipped with AMD EPYC Milan third generation processors (64 cores and 1TB of RAM) and four NVIDIA A100 GPU cards.

**Acknowledgments:** This work was funded by the National Institutes of Health (NIH) 1R01GM16324. The study was also supported in part by Georgia CTSA/Regenerative Engineering and Medicine (REM) Pilot Grants Award.

**Competing interests:** The authors declare no competing interests.

**Data availability:** Source Data are provided with this manuscript. Additional raw image and video data are available from the corresponding authors upon reasonable request.

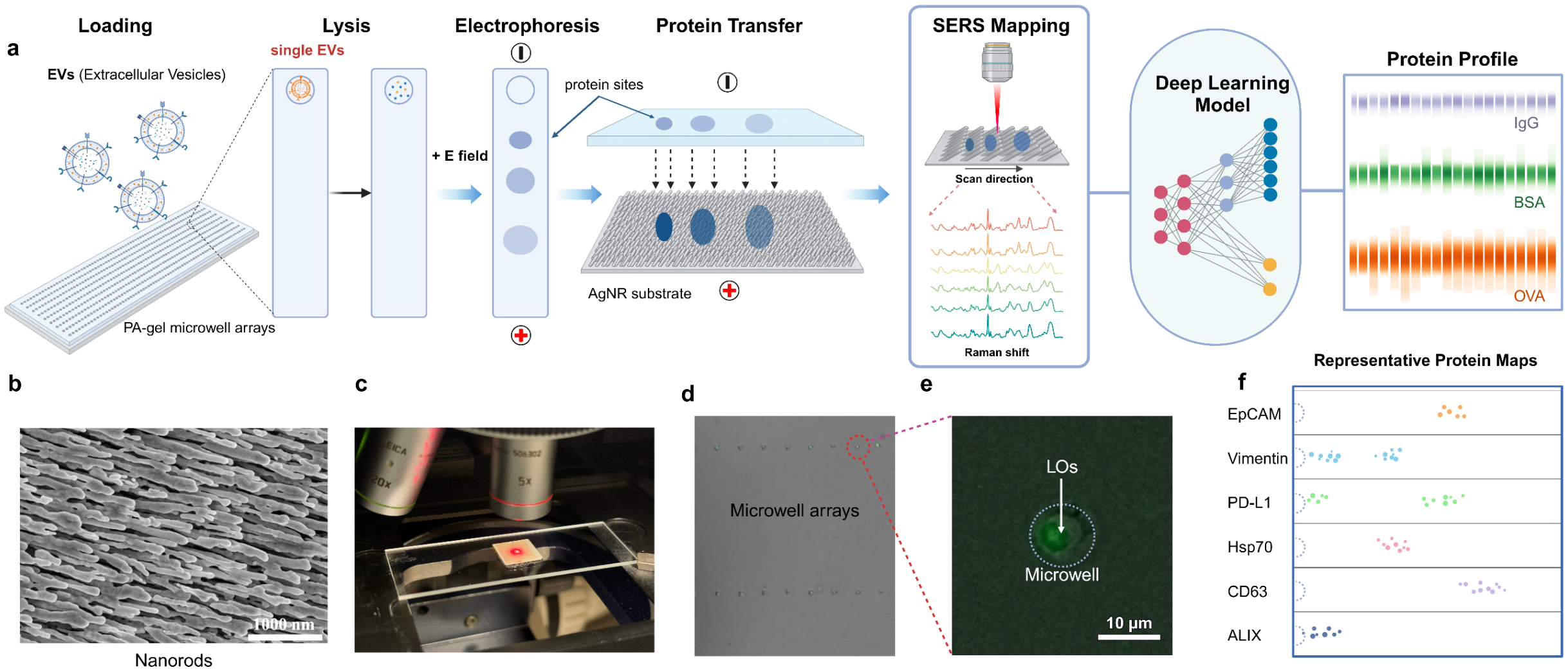

**Figure 1. Design and working principle of VesiBlot for label-free protein profiling of extracellular vesicles.** **(a)** Schematic illustration of the VesiBlot workflow. Extracellular vesicles (EVs) are loaded into polyacrylamide (PA) gel microwells and lysed to release their protein contents. The released proteins are separated according to their electrophoretic mobilities and subsequently transferred vertically onto a SERS substrate under an applied electric field. Spatially resolved SERS spectra are acquired along the electrophoretic separation direction and analyzed using a deep learning-based spectral extraction framework to resolve individual protein contributions and reconstruct their spatial distributions. **(b)** Representative scanning electron microscopy (SEM) image of the silica-coated silver nanorod ($AgNR@SiO_2$) array used as the SERS substrate. **(c)** Photograph of the experimental setup for spatially resolved SERS measurements. **(d)** Representative fluorescence microscopy image of the PA gel microwell array loaded with fluorescently labeled EVs. **(e)** Enlarged fluorescence image of an individual microwell indicated in (d), showing a fluorescently labeled LO. **(f)** Representative component-resolved spatial protein maps of six EV-associated proteins (EpCAM, vimentin, PD-L1, Hsp70, CD63 and ALIX) obtained through electrophoretic separation and reference-guided SERS spectral extraction.

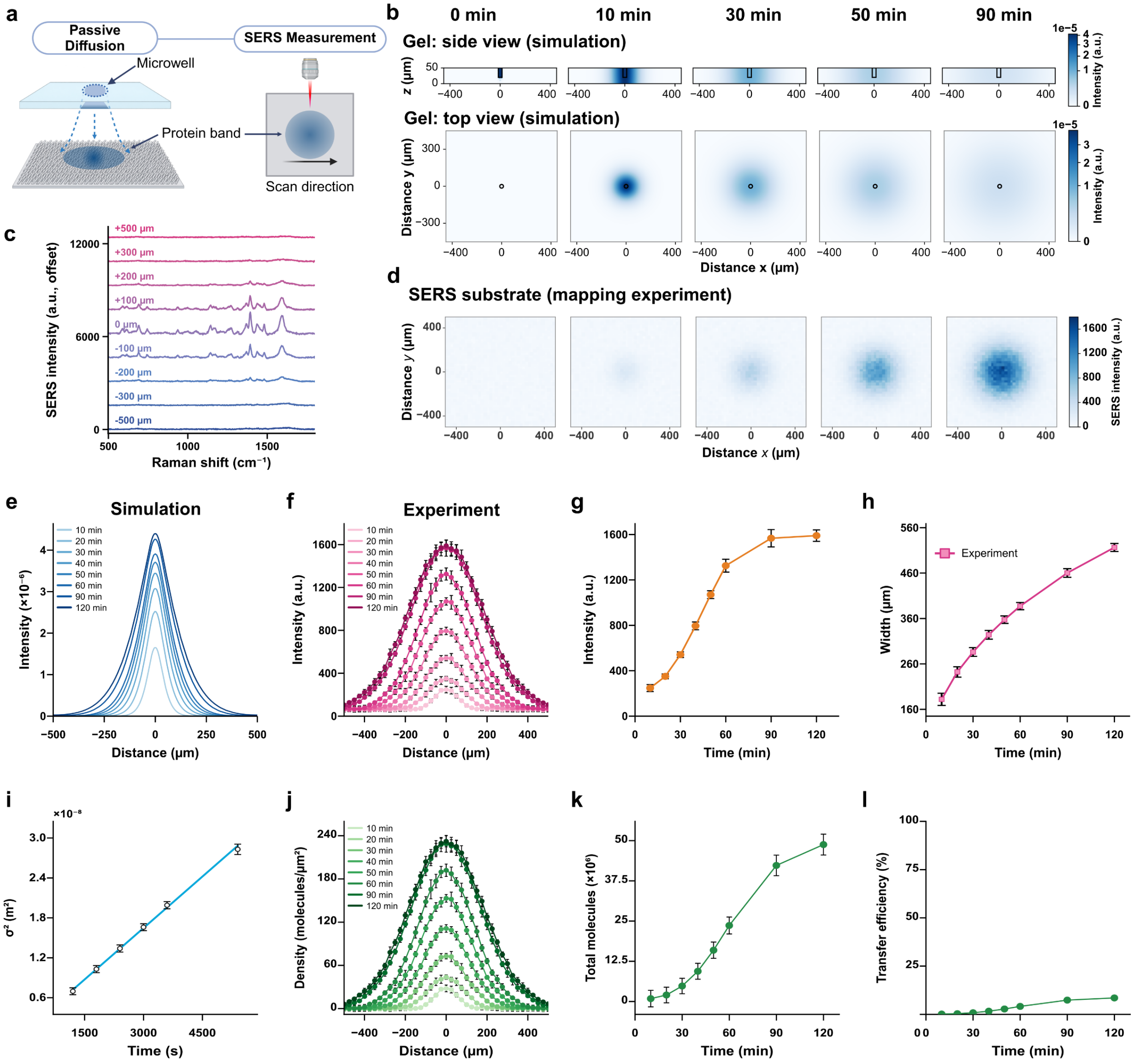

**Figure 2. Characterization of passive protein transfer from the polyacrylamide gel to the SERS substrate.** **(a)** Schematic illustration of diffusion-mediated protein transfer from the PA gel to the SERS substrate and subsequent spatially resolved SERS measurements. **(b)** COMSOL-simulated spatial distributions of proteins within the PA gel at different diffusion times (0, 10, 30, 50, and 90 min), shown in side and top views. **(c)** Representative SERS spectra of OVA-555 acquired at different lateral distances (-500 to 500 μm) from the center of the transferred protein area. The spectra are vertically offset for clarity. **(d)** Experimental SERS intensity maps of transferred OVA-555 on the SERS substrate at the corresponding diffusion times. Simulated **(e)** and experimentally measured **(f)** spatial intensity profiles of transferred proteins on the SERS substrate at diffusion times ranging from 10 to 120 min. Time-dependent evolution of the peak SERS intensity **(g)** and spatial width **(h)** of the transferred protein area. **(i)** Spatial variance ($\sigma^2$) of the protein distribution as a function of diffusion time, fitted using the diffusion model $\sigma^2(t) = \sigma_0^2 + 2Dt$, where $D$ is the effective diffusion coefficient. **(j)** Spatial profiles of protein surface density on the SERS substrate at different diffusion times, estimated from the corresponding SERS intensity profiles. Total number of protein molecules transferred to the SERS substrate **(k)** and corresponding protein transfer efficiency **(l)** as a function of diffusion time.

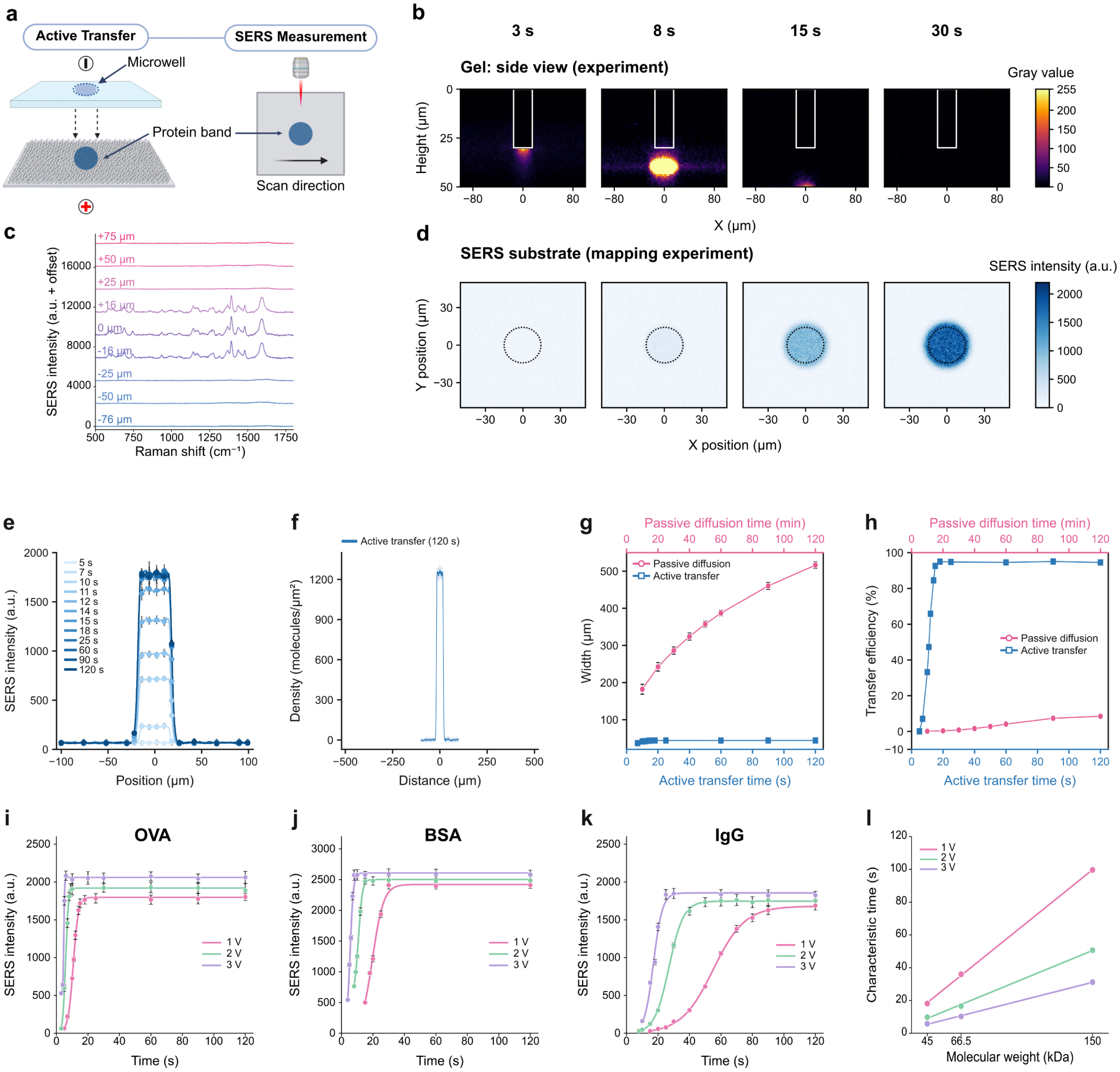

**Figure 3. Characterization and optimization of electrically driven protein transfer from the PA gel to the SERS substrate.** **(a)** Schematic illustration of electrically driven vertical protein transfer from the PA gel to the underlying SERS substrate and subsequent spatially resolved SERS measurements. **(b)** Cross-sectional confocal fluorescence images of the PA gel at different transfer times (3, 8, 15, and 30 s), showing vertical protein transport through the gel under an applied electric field. White outlines indicate the microwell boundaries. **(c)** Representative SERS spectra of OVA-555 acquired at different lateral distances from the center of the transferred protein area. The spectra are vertically offset for clarity. **(d)** Experimental SERS intensity maps of transferred proteins on the SERS substrate at different transfer times. **(e)** Spatial SERS intensity profiles of transferred proteins at transfer times ranging from 5 to 120 s. **(f)** Spatial profile of the estimated protein surface density on the SERS substrate after 120 s of electrically driven transfer. Time-dependent evolution of the spatial width **(g)** and protein transfer efficiency **(h)** for passive diffusion and electrically driven transfer. The upper and lower horizontal axes represent passive diffusion time (min)

and active transfer time (s), respectively. Time-dependent SERS intensities of ovalbumin (OVA, 45 kDa) **(i)**, bovine serum albumin (BSA, 66.5 kDa) **(j)**, and immunoglobulin G (IgG, 150 kDa) **(k)** under applied voltages of 1, 2, and 3 V. Solid curves represent fits to the experimental data. **(l)** Characteristic transfer time as a function of protein molecular weight under different applied voltages.

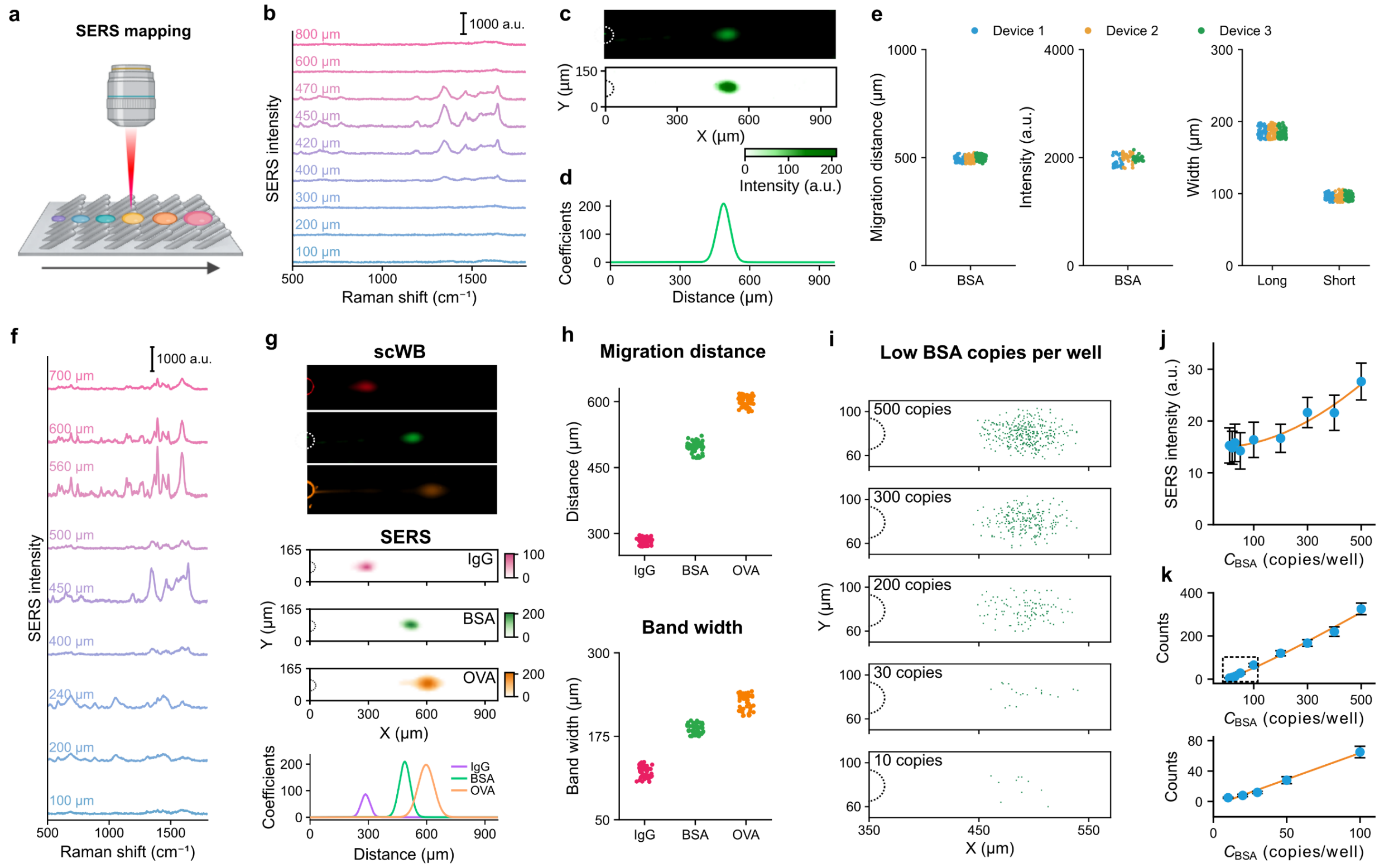

**Figure 4. Spatially resolved protein separation and low-copy-number detection. (a)** Schematic illustration of spatially resolved SERS mapping of electrophoretically separated proteins following vertical transfer onto the AgNR@$SiO_2$ substrate. **(b)** Representative SERS spectra of fluorescently labeled bovine serum albumin (BSA-488) acquired at different positions along the electrophoretic separation direction. The spectra are vertically offset for clarity. **(c)** Representative fluorescence microscopy image (top) and corresponding SERS-derived spatial coefficient map (bottom) of an electrophoretically separated BSA-488 band. **(d)** Spatial profile of the extracted BSA-488 spectral coefficients along the electrophoretic separation direction. **(e)** Comparison of BSA-488 migration distances, SERS intensities, and protein-band widths along the long and short axes across three independently fabricated devices. **(f)** Representative SERS spectra acquired at different migration positions following electrophoretic separation of a mixture of three fluorescently labeled model proteins: immunoglobulin G (IgG-647), bovine serum albumin (BSA-488), and ovalbumin (OVA-555). The spectra are vertically offset for clarity. **(g)** Fluorescence images obtained using conventional scWB (top), corresponding component-resolved SERS maps (middle), and spatial profiles of the extracted spectral coefficients (bottom) for IgG-647, BSA-488, and OVA-555. **(h)** Distributions of electrophoretic migration distances and protein-band widths for the three model proteins. **(i)** Representative digital SERS maps obtained at different nominal BSA-488 loading levels (500, 300, 200, 30, and 10 molecules per microwell). Each green dot represents a positive SERS event. **(j)** Analog SERS response as a function of the nominal BSA-488 copy number per microwell. **(k)** Digital SERS calibration curve relating the number of positive SERS events to the nominal BSA-488 copy number per microwell (top), with an enlarged view of the low-copy-number region (bottom). Orange solid lines in (j) and (k) represent fits to the experimental data.

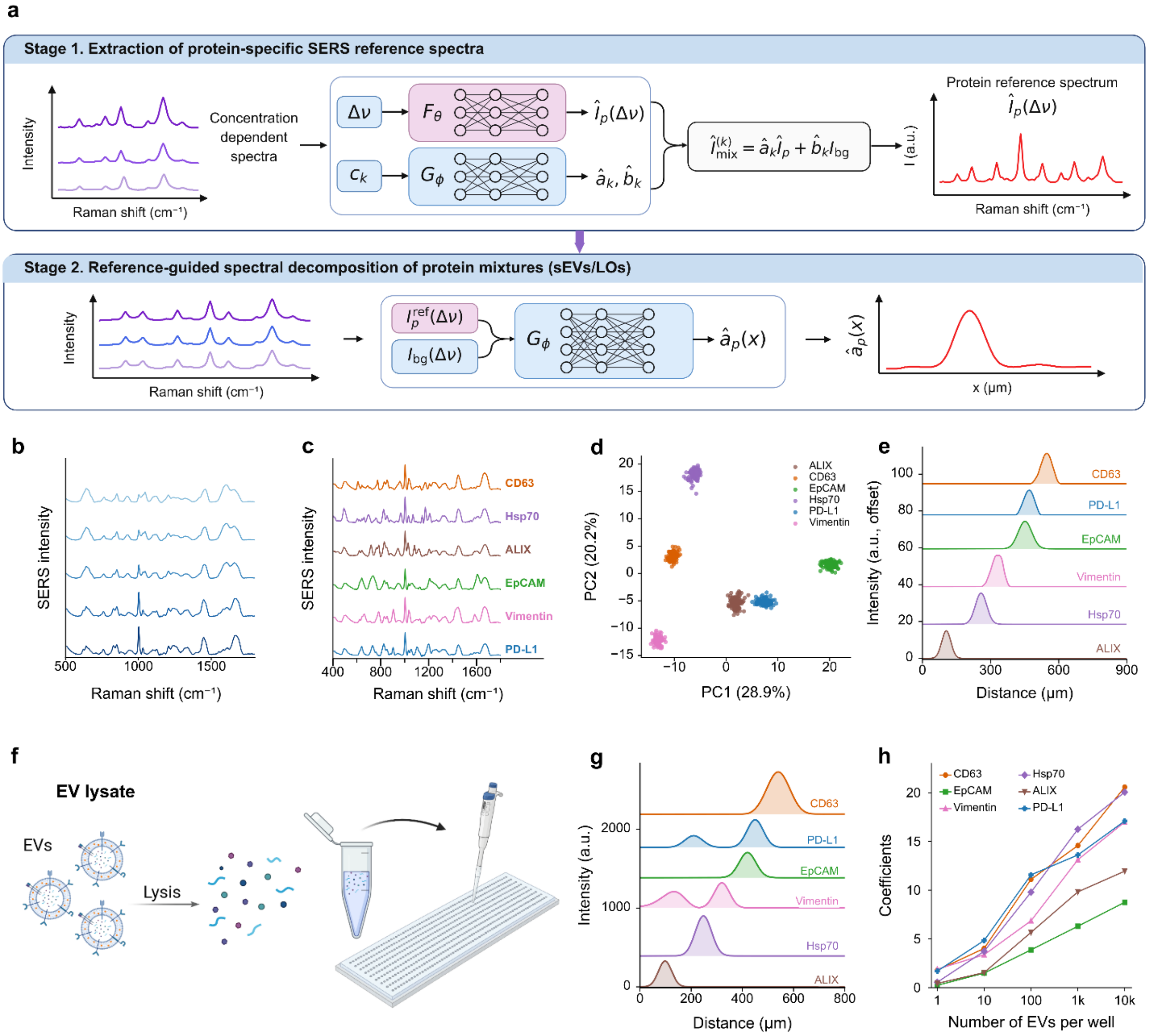

**Figure 5. Deep learning-based spectral extraction and component-resolved profiling of EV-associated proteins.** **(a)** Schematic illustration of the two-stage deep learning-based spectral analysis framework. In Stage 1, protein-specific SERS reference spectra are extracted from concentration-dependent SERS measurements using two parallel residual networks to recover the intrinsic protein spectrum and estimate the concentration-dependent protein and background coefficients. In Stage 2, the extracted protein reference spectra and experimentally measured background spectrum are used as fixed spectral inputs to decompose spatially resolved SERS spectra of complex protein mixtures and reconstruct the electrophoretic profiles of individual target proteins. **(b)** Representative concentration-dependent SERS spectra acquired at different protein concentrations and used as inputs for the extraction of protein-specific reference spectra. **(c)** Extracted protein-specific SERS reference spectra of CD63, Hsp70, ALIX, EpCAM, vimentin, and PD-L1. **(d)** Principal component analysis (PCA) of the SERS spectra of the six proteins, with PC1 and PC2 accounting for 28.9% and 20.2% of the total variance, respectively. **(e) )** Component-resolved spatial profiles of the six proteins following electrophoretic separation of the protein mixture. The profiles are vertically offset for clarity. **(f)** Schematic illustration of EV lysis and subsequent loading of the released proteins into the PA gel microwell array for VesiBlot analysis. **(g)** Extracted spatial profiles of the six target proteins in EV lysates obtained by reference-guided SERS spectral extraction, showing distinct migration positions and multiple electrophoretically resolved species of Vimentin and PD-L1. **(h)** Extracted protein-

specific spectral coefficients as a function of the nominal EV loading level, ranging from 1 to $10^4$ EV equivalents per microwell.

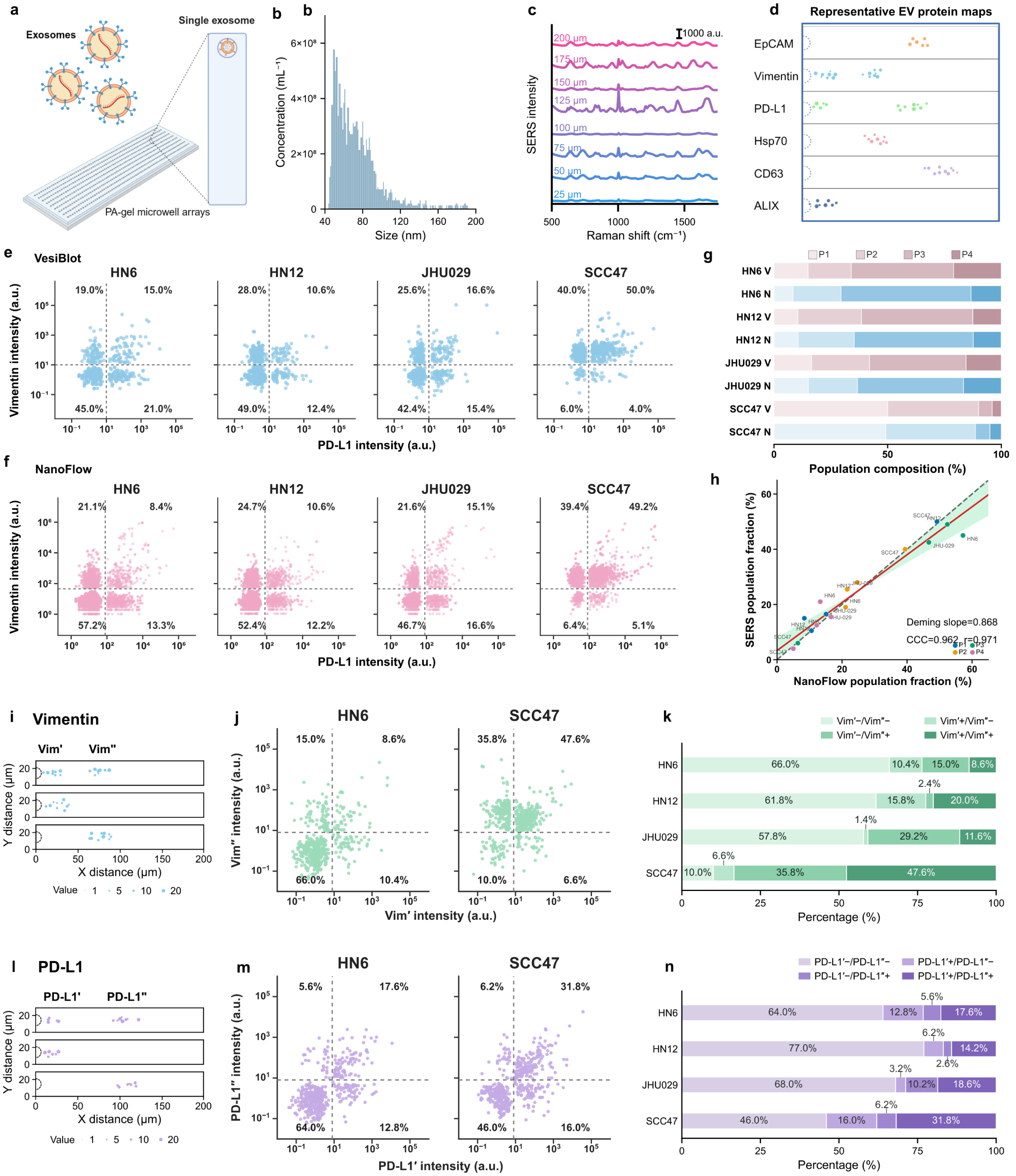

**Figure 6. Label-free protein and proteoform profiling of individual small extracellular vesicles using VesiBlot.** **(a)** Schematic of sEV loading into the PA gel microwell array for single-sEV analysis. **(b)** Size distribution of isolated sEVs measured by nanoflow cytometry. **(c)** Representative SERS spectra acquired at different electrophoretic migration positions following vesicle lysis, protein separation, and vertical protein transfer. The spectra are vertically offset for clarity. **(d)** Representative spatial maps of six EV-associated proteins (EpCAM, Vimentin, PD-L1, Hsp70, CD63, and ALIX) obtained by reference-guided SERS spectral extraction. **(e)** Single-sEV co-expression of Vimentin and PD-L1 across four head and neck

cancer cell lines (HN6, HN12, JHU029, and SCC47) measured by VesiBlot. **(f)** Corresponding single-sEV co-expression distributions measured by nanoflow cytometry. **(g)** Comparison of the four Vimentin/PD-L1 co-expression states measured by VesiBlot (V) and nanoflow cytometry (N). **(h)** Agreement between the population fractions obtained using the two methods. The red solid line represents the Deming regression fit, the dashed line indicates identity, and the shaded region represents the confidence interval. **(i)** Representative spatial maps of electrophoretically resolved Vimentin proteoforms in individual sEVs. **(j)** Single-sEV distributions of Vim' and Vim" in HN6- and SCC47-derived sEVs. **(k)** Distribution of the four Vimentin proteoform states across the four cell lines. **(l)** Representative spatial maps of electrophoretically resolved PD-L1 proteoforms in individual sEVs. **(m)** Single-sEV distributions of PD-L1' and PD-L1" in HN6- and SCC47-derived sEVs. **(n)** Distribution of the four PD-L1 proteoform states across the four cell lines. Vim' and PD-L1' denote the higher-apparent-molecular-mass species, whereas Vim" and PD-L1" denote the lower-apparent-molecular-mass species. Dashed lines in (e, f, j, m) indicate quadrant thresholds, and percentages indicate the fraction of sEVs in each quadrant.

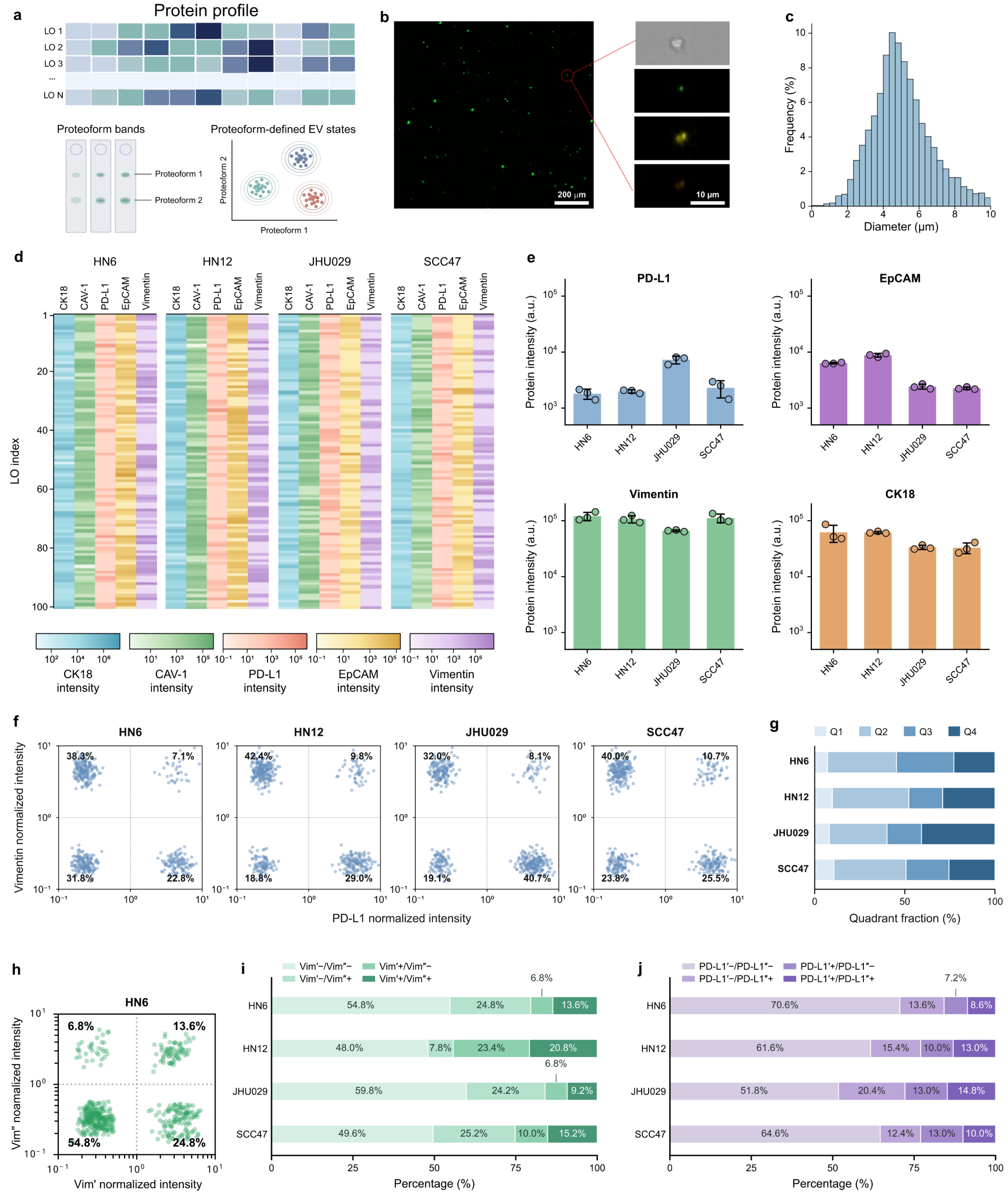

**Figure 7. Label-free protein and proteoform profiling of individual large oncosomes using VesiBlot.** **(a)** Schematic illustration of individual large oncosome (LO) protein profiling and classification of proteoform-defined molecular states based on electrophoretically resolved protein bands. **(b)** Representative fluorescence microscopy image of isolated LOs, with enlarged bright-field and fluorescence images of an individual LO. Scale bars, 200 μm (overview) and 10 μm (enlarged images). **(c)** Diameter distribution of isolated LOs determined by imaging flow cytometry. **(d)** Individual-LO protein profiles of cytokeratin 18 (CK18), caveolin-1 (CAV-1), PD-L1, EpCAM, and Vimentin measured by VesiBlot across four head and neck cancer cell lines (HN6, HN12, JHU029, and SCC47). Each row represents an individual LO, with 100 LOs shown for each cell line. Protein-specific color scales indicate the corresponding SERS-derived protein intensities. **(e)** Protein intensities of PD-L1, EpCAM, Vimentin, and CK18 across the four LO populations. Individual device measurements and mean ± SD are shown ($n = 3$ independent devices). **(f)** Individual-LO co-expression distributions of Vimentin and PD-L1 across the four cell lines. **(g)** Distribution of the four Vimentin/PD-L1 co-expression states across the four LO populations. **(h)** Individual-LO distribution of the two electrophoretically resolved Vimentin proteoforms (Vim' and Vim") in HN6-derived LOs measured by VesiBlot. **(i)** Distribution of the four Vimentin proteoform states across the four LO populations. **(j)** Distribution of the four PD-L1 proteoform states across the four LO populations. Vim' and PD-L1' denote the higher-apparent-molecular-mass species, whereas Vim" and PD-L1" denote the lower-apparent-molecular-mass species. Dashed lines in (f) and (h) indicate quadrant thresholds, and percentages indicate the fraction of LOs in each quadrant.

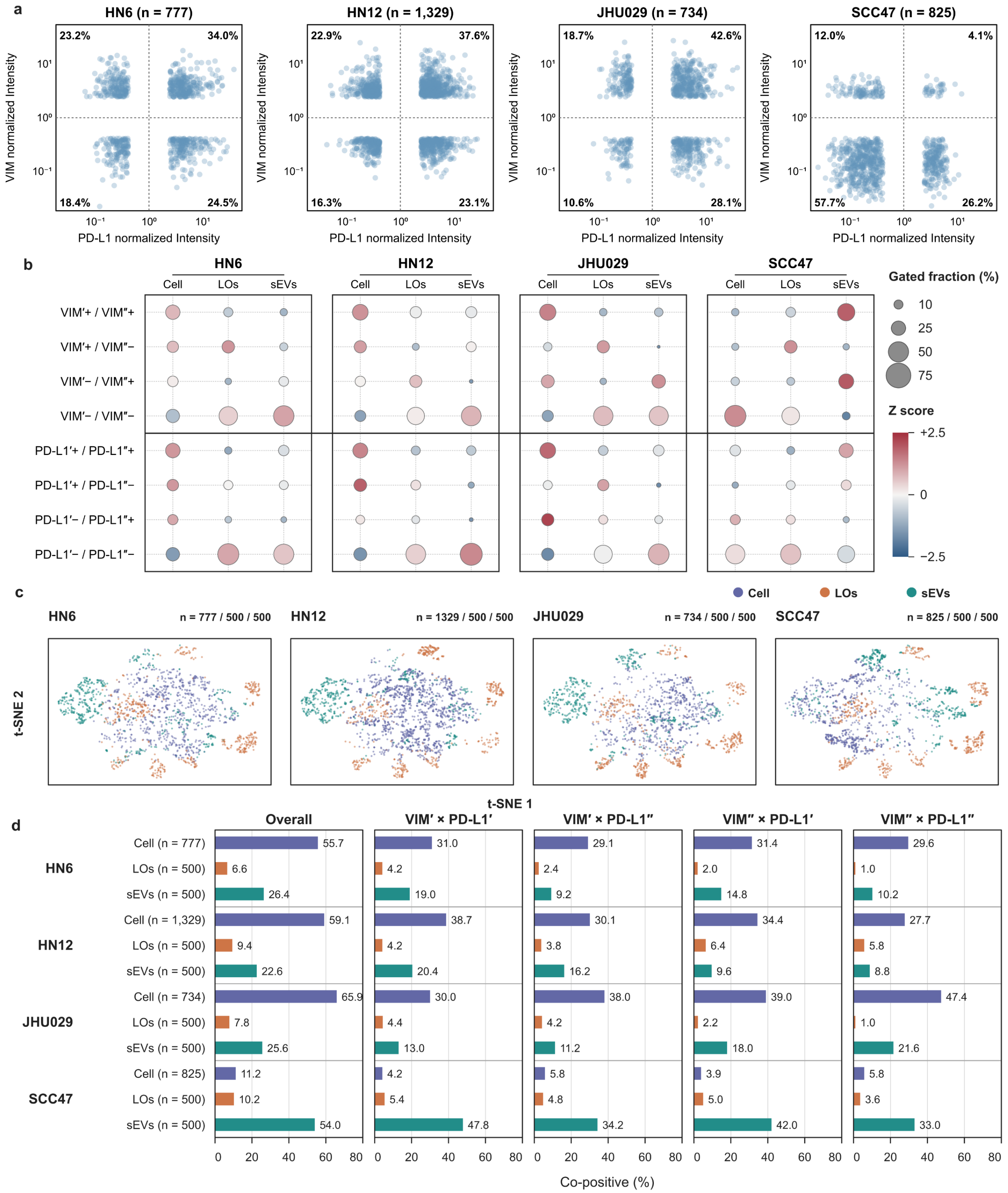

**Figure 8. Comparative analysis of Vimentin and PD-L1 protein and proteoform profiles across parental cells, large oncosomes, and small extracellular vesicles. (a)** Scatter plots of gate-normalized total PD-L1 and Vimentin (VIM) signals in HN6, HN12, JHU029, and SCC47 cells. The total signal for each protein was calculated as the sum of the areas under the curve (AUCs) of its two electrophoretically resolved proteoforms. Dashed lines indicate quadrant thresholds, and percentages indicate the fraction of cells in each quadrant. **(b)** Distribution of the

four Vimentin and PD-L1 proteoform states across parental cells, large oncosomes (LOs), and small extracellular vesicles (sEVs) derived from the four cell lines. Dot size represents the percentage of cells or vesicles in each proteoform state, and color represents the corresponding Z score standardized across the 12 sample groups for each proteoform state. **(c)** t-distributed stochastic neighbor embedding (t-SNE) of parental cells, LOs, and sEVs based on the four gate-normalized proteoform signals (Vim', Vim", PD-L1', and PD-L1") following $\log_{10}$ transformation. A single t-SNE embedding was computed across all sample groups and displayed separately for each cell line. Each point represents an individual cell or vesicle. **(d)** Comparison of overall proteins and the co-positive fractions of four proteoform combinations (Vim'/PD-L1', Vim'/PD-L1", Vim"/PD-L1', and Vim"/PD-L1") across parental cells, LOs, and sEVs. Overall co-positivity was defined as the detection of at least one proteoform of each protein, whereas proteoform-specific co-positivity required the detection of both indicated proteoforms. The number of individual cells or vesicles analyzed (n) is indicated in the corresponding panels.